\documentclass[sigplan,screen]{acmart}
\usepackage{soul}

\setcopyright{cc}
\setcctype{by-nc-nd}
\acmDOI{10.1145/3843750.3843845}
\acmYear{2026}
\copyrightyear{2026}
\acmISBN{979-8-4007-2986-7/2026/10}
\acmConference[LMPL '26]{Proceedings of the 2nd ACM SIGPLAN International Workshop on Language Models and Programming Languages}{October 4--9, 2026}{Oakland, CA, USA}
\acmBooktitle{Proceedings of the 2nd ACM SIGPLAN International Workshop on Language Models and Programming Languages (LMPL '26), October 4--9, 2026, Oakland, CA, USA}
\acmSubmissionID{splashws26lmplmain-p85-p}
\received{2026-07-10}
\received[accepted]{2026-08-14}

\usepackage{amsmath,amsfonts,bm}

\def\eqref#1{equation~\ref{#1}}

\def\1{\bm{1}}

\DeclareMathAlphabet{\mathsfit}{\encodingdefault}{\sfdefault}{m}{sl}
\SetMathAlphabet{\mathsfit}{bold}{\encodingdefault}{\sfdefault}{bx}{n}

\newcommand{\E}{\mathbb{E}}

\newcommand{\R}{\mathbb{R}}

\usepackage[group-separator={,}]{siunitx}
\usepackage{booktabs} 
\usepackage{listings}
\usepackage{enumitem}
\usepackage{threeparttable}
\usepackage{multirow}
\usepackage{hhline}
\usepackage{subcaption}
\usepackage{array}
\usepackage{pifont}
\usepackage{dsfont}
\usepackage{microtype}
\usepackage{stmaryrd}

\usepackage{amssymb}
\usepackage{bbm}
\usepackage{xspace}
\usepackage[normalem]{ulem}
\usepackage{colortbl}
\usepackage{tkz-euclide}
\usepackage[framemethod=tikz]{mdframed}
\usepackage{empheq}
\usepackage[most]{tcolorbox}
\usepackage{adjustbox}
\usepackage{wrapfig}
\usepackage[capitalize]{cleveref}
\usepackage{algorithm}
\usepackage{algorithmic}
\usepackage{pgfplots}
\pgfplotsset{compat=1.18}
\usepgfplotslibrary{groupplots}
\usepackage{pgfplotstable}
\usetikzlibrary{positioning, arrows.meta, calc}
\usepackage{bm}
\usepackage{CJKutf8}
\usepackage[encapsulated]{CJK}

\usepackage{balance}
\expandafter\def\expandafter\UrlBreaks\expandafter{\UrlBreaks
  \do\a\do\b\do\c\do\d\do\e\do\f\do\g\do\h\do\i\do\j%
  \do\k\do\l\do\m\do\n\do\o\do\p\do\q\do\r\do\s\do\t%
  \do\u\do\v\do\w\do\x\do\y\do\z\do\A\do\B\do\C\do\D%
  \do\E\do\F\do\G\do\H\do\I\do\J\do\K\do\L\do\M\do\N%
  \do\O\do\P\do\Q\do\R\do\S\do\T\do\U\do\V\do\W\do\X%
  \do\Y\do\Z}

\newtheorem{example}{Example}[section]

\newcommand{\toolname}[0]{LAMT\xspace}
\newcommand\sqlqry{q}
\newcommand\sqltbls{\mathbf{t}}
\newcommand\sqltbl{t}
\newcommand\schema{s}
\newcommand{\dlct}[2]{{#1}^{#2}}
\newcommand\exec{\mathrm{EXE}}
\newcommand\muscore{\mathrm{MS}}
\newcommand\threshold{\tau}

\newcommand\circled[1]{\raisebox{0pt}{\textcircled{\raisebox{0pt}{\small #1}}}}

\begin{document}

\title{Detecting Database Migration Non-equivalence through LLM-Assisted Mutation-Score-Guided Testing}

\author{Yuhao Zhang}
\correspondingauthor
\orcid{0000-0002-6725-1686}
\affiliation{%
  \institution{AWS AI Labs}
  \city{New York}
  \country{USA}
}
\email{yhzhangh@amazon.com}

\author{Sayan Ghosh}
\orcid{0009-0005-4204-8496}
\affiliation{%
  \institution{AWS AI Labs}
  \city{Santa Clara}
  \country{USA}
}
\email{sghoshnc@amazon.com}

\author{Amit Kachroo}
\orcid{0000-0002-6688-7084}
\affiliation{%
  \institution{AWS AI Labs}
  \city{Santa Clara}
  \country{USA}
}
\email{amkachro@amazon.com}

\author{Jun Huan}
\orcid{0000-0002-7020-1604}
\affiliation{%
  \institution{AWS AI Labs}
  \city{Santa Clara}
  \country{USA}
}
\email{lukehuan@amazon.com}

\begin{abstract}
Database migration involves translating schemas, data, and queries from one database system to another. Query translation, a key step in this process, is widely practiced but error-prone: subtle semantic differences between SQL dialects can cause silent data corruption and incorrect query results.
As migrations increasingly rely on LLMs, the translated queries lack equivalence validations.
Existing formal verification tools cannot handle the full range of features in SQL dialects, and differential testing provides no confidence measure when all tests pass.

We propose \toolname, an LLM-assisted mutation-score-guided testing approach that addresses both problems.
Given a pair of pre-migration and post-migration SQL queries, \toolname operates as an adversarial loop: an LLM table generator produces test data aimed at \emph{killing} query mutants, i.e., exposing behavioral differences, while an LLM query generator produces mutants that attempt to \emph{evade} detection by the current test suite.
The resulting mutation score is then calibrated into a confidence threshold that estimates the risk of undetected non-equivalent pairs.
We evaluate \toolname on 1,035 cross-dialect migration pairs spanning three dialect pairs.
Query-aware table generation reduces the average false negative rate from 58.3\% to 20.0\% with 4 more generated tables.
The mutation score calibration provides directional confidence estimates, though a gap between estimated and true FNR remains, particularly for weaker models.
\end{abstract}



\maketitle

\section{Introduction}

Database migration is the process of moving schemas, data, and queries from one database system to another and is widely practiced in industry.
Organizations migrate databases to reduce licensing costs, adopt cloud-native services, or retire legacy platforms~\cite{gcp_migration,aws_migration,aws_migration_our}.
When query translations introduce semantic errors, they can go undetected until production data is corrupted or query results silently diverge from the original system.

The core technical challenge is that each database engine implements its own SQL dialect (e.g., MySQL, PostgreSQL, DuckDB, SQLite), and these dialects differ not only in syntax but in subtle semantic behaviors.
For example, MySQL's default collation performs case-insensitive string comparison while PostgreSQL is case-sensitive; MySQL truncates integer division while PostgreSQL preserves decimal precision; PostgreSQL's \texttt{||} operator propagates NULL while DuckDB's \texttt{concat()} treats NULL as empty string.
These differences mean that a syntactically valid translation may nonetheless produce different results on specific inputs.
As organizations increasingly turn to large language models (LLMs) to automate dialect translation~\cite{cracksql}, validating the equivalence of the output becomes critical, since LLM-generated translations lack systematic validations.

Existing approaches are insufficient for this task. First, \emph{formal verification} tools such as SQLSolver~\cite{sqlsolver} can provide provable guarantees but remain limited in the SQL features they support and target same-dialect equivalence rather than cross-dialect migration.
Second, \emph{differential testing} can find provably non-equivalent pairs by finding an input that produces different outputs on the source and target queries~\cite{mckeeman1998differential}. However, when all tests pass, there is no measure of how thoroughly the input space has been explored.
Third, \emph{coverage-based testing} is ineffective for SQL: queries are declarative, so statement coverage is trivially 100\% for any non-empty input. Defining meaningful coverage over the data dimension requires symbolic analysis of query plans~\cite{sqlcoverage,dbadequacy}, which is hard for complex queries.

In this paper, we propose \toolname (\textbf{L}LM-\textbf{A}ssisted \textbf{M}utation-score-guided \textbf{T}esting), an approach that uses mutation testing to both \emph{guide} test data generation and \emph{quantify confidence} in migration equivalence.
\textbf{Our key insights} are that 1) the \emph{mutation kill matrix}, which records which generated tables kill which query mutants, provides a guidance signal for generating increasingly targeted test data, and 2) the mutation score that can be calibrated into a confidence estimate governing the equivalence decision.
Specifically, \toolname generates query-aware test data guided by mutation scores.
The approach operates as an adversarial loop: an LLM-assisted \emph{table generator} produces test data aimed at \emph{killing} as many query mutants as possible, while an LLM-assisted \emph{query generator} produces mutants that attempt to \emph{evade} the current test suite.
This interplay drives the table generator to produce increasingly targeted test data.
The mutation score of the resulting test suite is then calibrated to estimate the false negative risk of releasing a pair as equivalent.

We evaluate \toolname on 1,035 migration pairs spanning across three dialect pairs (MySQL $\to$ PostgreSQL, PostgreSQL $\to$ DuckDB, SQLite $\to$ PostgreSQL).
We show that query-aware table generation reduces the average FNR from 58.3\% (seed-only) to 20.0\% with 4 additional LLM calls, at an average cost of \$0.34/query.
Second, query mutants provide mixed benefits. They improve detection at low budgets but do not consistently outperform pure query-aware table generation at higher budgets.
Third, the mutation score calibration provides directional confidence estimates with an average calibration gap of only 6.5 percentage points for Opus 4.6, but a considerable 18.5 gap for a weaker model Sonnet 4.6.

This paper makes the following contributions:
\begin{itemize}
    \item We propose \toolname, a mutation-score-guided testing approach for cross-dialect SQL migration equivalence that uses LLMs to generate query-aware test data and query mutants.
    \item We introduce a confidence calibration method that maps mutation scores to estimated false negative rates.
    \item We evaluate \toolname on 1,035 migration pairs across three dialect pairs, providing an empirical analysis of cost-effectiveness trade-offs and calibration quality.
\end{itemize}

\section{Problem Definition}
\label{sec: perturb_def}

A database migration translates a source query from one SQL dialect $u$ (e.g., MySQL) to a target dialect $v$ (e.g., PostgreSQL).
The input to our problem is a migration pair: two (schema, query) tuples $(\dlct{\schema}{u}, \dlct{\sqlqry}{u})$ and $(\dlct{\schema}{v}, \dlct{\sqlqry}{v})$.
The goal is to determine whether the two queries are equivalent, i.e., whether they produce identical results on all valid inputs.

A database in dialect $u$ comprises:
\begin{enumerate}
    \item a \emph{schema} $\dlct{\schema}{u}$, defining table structures and integrity constraints (column types, keys, check constraints),
    \item a \emph{query} $\dlct{\sqlqry}{u}$, a SELECT statement that retrieves or transforms data,
    \item \emph{data} $\sqltbls$, consisting of table instances $\sqltbl_1,\ldots,\sqltbl_m$ satisfying the schema constraints, denoted $\sqltbls \models \dlct{\schema}{u}$.
\end{enumerate}
In practice, production data $\sqltbls$ is unavailable for testing.
Therefore, equivalence validation should proceed \emph{without} access to the actual data.

\subsection{Query Equivalence}
Let $\exec{(\sqltbls, \sqlqry)}$ denote the result of executing query $\sqlqry$ on data $\sqltbls$.
We define a migration pair to be \textit{equivalent} if and only if:
\begin{align}
    \forall \sqltbls.\quad \sqltbls \models \dlct{\schema}{u} \wedge \sqltbls \models \dlct{\schema}{v}  \Longrightarrow \exec(\sqltbls, \dlct{\sqlqry}{u}) = \exec(\sqltbls, \dlct{\sqlqry}{v}) \label{eq: eq2}
\end{align}
Both queries produce identical results on any valid data.
If a test instance $\sqltbls$ produces differing results ($\exec(\sqltbls, \dlct{\sqlqry}{u}) \neq \exec(\sqltbls, \dlct{\sqlqry}{v})$), we call it a \textit{critical test} that \textit{falsifies} the migration pair.
Note that Eq.~\ref{eq: eq2} validates query equivalence under the assumption that both schemas accept the input data. It does not verify the schema equivalence, i.e., whether the two schemas accept the same set of inputs.
We leave detecting schema-level divergences to future work.
While our approach generalizes to stored procedures, we restrict the main evaluation to SELECT queries and discuss how to extend to stored procedures in the Appendix.

\begin{example}[An equivalent migration pair]
\label{exp: eq_ex1}
Consider a table \texttt{Sales\_Orders(Order\_Quantity BIGINT)}. The following MySQL and PostgreSQL queries count orders with quantity above 5:
\begin{tcolorbox}[colback=blue!3, colframe=blue!30, title=MySQL ($\dlct{\sqlqry}{u}$), boxsep=1pt, left=3pt, right=3pt, top=1pt, bottom=1pt, toptitle=1pt, bottomtitle=1pt]
\footnotesize
\texttt{SELECT SUM(IF(Order\_Quantity > 5, 1, 0)) FROM Sales\_Orders}
\end{tcolorbox}
\vspace{-1em}
\begin{tcolorbox}[colback=teal!5, colframe=teal!40, title=PostgreSQL ($\dlct{\sqlqry}{v}$), boxsep=1pt, left=3pt, right=3pt, top=1pt, bottom=1pt, toptitle=1pt, bottomtitle=1pt]
\footnotesize
\texttt{SELECT SUM(CASE WHEN Order\_Quantity > 5 THEN 1 ELSE 0 END) FROM Sales\_Orders}
\end{tcolorbox}

MySQL's \texttt{IF(cond, a, b)} and PostgreSQL's \texttt{CASE WHEN cond THEN a ELSE b END} are semantically equivalent. For any valid data, both queries produce the same result.
\end{example}

\begin{example}[A non-equivalent migration pair (case sensitivity)]
\label{exp: in_eq_ex1}
Consider tables \texttt{geographic(city TEXT, county TEXT)} and \texttt{location(id\_restaurant INT, city TEXT)}. The following pair counts distinct restaurants in a given county:

\begin{tcolorbox}[colback=blue!3, colframe=blue!30, title=MySQL ($\dlct{\sqlqry}{u}$), boxsep=1pt, left=3pt, right=3pt, top=1pt, bottom=1pt, toptitle=1pt, bottomtitle=1pt]
\footnotesize
\texttt{SELECT COUNT(DISTINCT T1.id\_restaurant)}\\
\texttt{FROM location AS T1 JOIN geographic AS T2 ON T1.city = T2.city}\\
\texttt{WHERE T2.county = 'alameda county'}
\end{tcolorbox}
\vspace{-1em}
\begin{tcolorbox}[colback=teal!5, colframe=teal!40, title=PostgreSQL ($\dlct{\sqlqry}{v}$), boxsep=1pt, left=3pt, right=3pt, top=1pt, bottom=1pt, toptitle=1pt, bottomtitle=1pt]
\footnotesize
\texttt{SELECT COUNT(DISTINCT "T1"."id\_restaurant")}\\
\texttt{FROM "location" AS "T1" JOIN "geographic" AS "T2" ON "T1"."city"="T2"."city"}\\
\texttt{WHERE "T2"."county" = 'alameda county'}
\end{tcolorbox}

The benchmark's fixed test data contains only exact-case matches (e.g., county = \texttt{`alameda county'}), so both queries return the same result and the non-equivalence goes undetected.

However, in default, MySQL performs case-insensitive comparison while PostgreSQL's TEXT is case-sensitive. When the data contains \texttt{county = `Alameda County'}, MySQL matches but PostgreSQL does not. The test $\sqltbls$ with mixed-case county values is a critical test that falsifies this pair.
\end{example}

\subsection{Problem Challenges}

Given database execution engines for both dialects, query equivalence can be tested by executing both queries on a test instance $\sqltbls$ and comparing results.
The challenge lies in \emph{generating} effective test data and \emph{quantifying confidence} when no discrepancy is found.

\paragraph{Challenge 1: Effective test generation without ground-truth data.}
The space of valid data instances is infinite.
Naive random generation is unlikely to trigger subtle behavioral differences.
As Example~\ref{exp: non_critical} shows, a test must target the specific semantic discrepancy to be effective.

\begin{example}[A non-critical test vs.\ a critical test]
\label{exp: non_critical}
Continuing Example~\ref{exp: in_eq_ex1}: the discrepancy in outputs falsifies the migration pair. An effective approach must generate data like $\sqltbls'$ that targets the collation difference.

\begin{tcolorbox}[colback=gray!5, colframe=gray!40, title={\small Non-critical test $\sqltbls$ (does not falsify)}, boxsep=1pt, left=3pt, right=3pt, top=1pt, bottom=1pt, toptitle=1pt, bottomtitle=1pt]
\footnotesize
\texttt{geographic}: \texttt{(`Oakland', `alameda county')}\\
\texttt{location}: \texttt{(1, `Oakland')}\\[2pt]
$\to$ Both MySQL and PostgreSQL return count = 1.
\end{tcolorbox}
\vspace{-1em}
\begin{tcolorbox}[colback=red!3, colframe=red!30, title={\small Critical test $\sqltbls'$ (falsifies the pair)}, boxsep=1pt, left=3pt, right=3pt, top=1pt, bottom=1pt, toptitle=1pt, bottomtitle=1pt]
\footnotesize
\texttt{geographic}: \texttt{(`Berkeley', `Alameda County')}\\
\texttt{location}: \texttt{(1, `Berkeley'), (2, `Berkeley')}\\[2pt]
$\to$ MySQL returns count = 2 (case-insensitive: \texttt{`Alameda County'} matches \texttt{`alameda county'})\\
$\to$ PostgreSQL returns count = 0 (case-sensitive: no match)
\end{tcolorbox}
\end{example}

\paragraph{Challenge 2: Confidence quantification for passing pairs.}
Testing can demonstrate the \emph{presence} of non-equivalence but cannot prove equivalence.
When all generated tests pass, two unsatisfying options exist: 1) report as equivalent: minimizes manual effort but risks false negatives, 2) report as unknown: eliminates false negatives but requires every passing pair to undergo manual inspection, which does not scale.
A practical approach must provide a threshold to trade off between these extremes, deriving a quantified confidence that enables practitioners to choose their operating point.

\section{Approach}
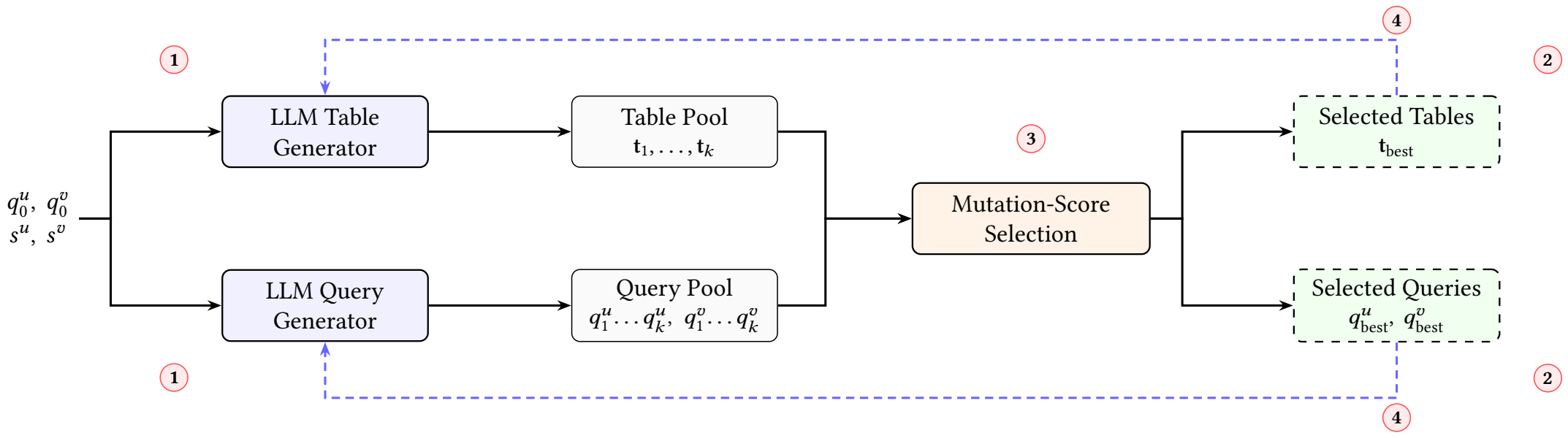
\begin{figure*}
    \centering
    \resizebox{0.8\textwidth}{!}{\begin{tikzpicture}[
    node distance=0.9cm and 1.6cm,
    box/.style={draw, rounded corners=3pt, minimum height=0.9cm, minimum width=2.6cm, align=center, font=\small},
    genbox/.style={box, fill=blue!6, line width=0.6pt},
    selbox/.style={box, fill=orange!10, line width=0.6pt, minimum width=3.0cm},
    outbox/.style={box, fill=green!6, line width=0.6pt, dashed},
    pool/.style={draw, rounded corners=3pt, minimum height=0.9cm, minimum width=2.6cm, align=center, font=\small, fill=gray!4},
    arr/.style={-{Stealth[length=5pt]}, thick},
    feedback/.style={-{Stealth[length=5pt]}, thick, densely dashed, blue!60},
    circnum/.style={circle, draw=red!70, fill=red!8, inner sep=1.5pt, font=\scriptsize\bfseries},
]

\node[font=\small, align=center] (input) {$\dlct{\sqlqry}{u}_0,\ \dlct{\sqlqry}{v}_0$\\[1pt]$\dlct{\schema}{u},\ \dlct{\schema}{v}$};

\node[genbox, right=1.8cm of input, yshift=1.1cm] (tablegen) {LLM Table\\Generator};
\node[genbox, right=1.8cm of input, yshift=-1.1cm] (querygen) {LLM Query\\Generator};

\node[pool, right=1.8cm of tablegen] (tablepool) {Table Pool\\[-1pt]{\footnotesize$\sqltbls_1,\ldots, \sqltbls_k$}};
\node[pool, right=1.8cm of querygen] (querypool) {Query Pool\\[-1pt]{\footnotesize$\dlct{\sqlqry}{u}_1\!\ldots\dlct{\sqlqry}{u}_k$,\; $\dlct{\sqlqry}{v}_1\!\ldots\dlct{\sqlqry}{v}_k$}};

\node[selbox] at ($(tablepool.east)!0.5!(querypool.east) + (3.2,0)$) (selection) {Mutation-Score\\Selection};

\node[outbox, right=1.8cm of selection, yshift=1.1cm] (outtables) {Selected Tables\\[-1pt]{\footnotesize$\sqltbls_{\mathrm{best}}$}};
\node[outbox, right=1.8cm of selection, yshift=-1.1cm] (outqueries) {Selected Queries\\[-1pt]{\footnotesize$\dlct{\sqlqry}{u}_{\mathrm{best}},\ \dlct{\sqlqry}{v}_{\mathrm{best}}$}};

\draw[arr] (input.east) -- ++(0.4,0) |- (tablegen.west);
\draw[arr] (input.east) -- ++(0.4,0) |- (querygen.west);

\draw[arr] (tablegen.east) -- (tablepool.west);
\draw[arr] (querygen.east) -- (querypool.west);

\draw[arr] (tablepool.east) -- ++(0.6,0) |- (selection.west);
\draw[arr] (querypool.east) -- ++(0.6,0) |- (selection.west);

\draw[arr] (selection.east) -- ++(0.4,0) |- (outtables.west);
\draw[arr] (selection.east) -- ++(0.4,0) |- (outqueries.west);

\draw[feedback] (outtables.north) -- ++(0, 0.7) -| (tablegen.north);
\draw[feedback] (outqueries.south) -- ++(0, -0.7) -| (querygen.south);

\node[circnum] at ([xshift=-0.6cm, yshift=0.45cm]tablegen.north west) {1};
\node[circnum] at ([xshift=-0.6cm, yshift=-0.45cm]querygen.south west) {1};
\node[circnum] at ([yshift=0.55cm]selection.north) {3};
\node[circnum] at ([xshift=0.6cm, yshift=0.45cm]outtables.north east) {2};
\node[circnum] at ([xshift=0.6cm, yshift=-0.45cm]outqueries.south east) {2};
\node[circnum] at ($(outtables.north) + (0, 0.95)$) {4};
\node[circnum] at ($(outqueries.south) + (0, -0.95)$) {4};

\end{tikzpicture}}
    \vspace{-0.5em}
    \caption{Overview of \toolname. Given a migration pair $(\dlct{\schema}{u}, \dlct{\sqlqry}{u})$ and $(\dlct{\schema}{v}, \dlct{\sqlqry}{v})$, the approach iteratively generates candidate data instances and query mutants via LLMs \circled{1}, selects the best candidates using mutation scores \circled{3}, and feeds the mutation kill matrix and selections back \circled{4} to drive increasingly diverse generation. The outputs \circled{2} are candidate tables for falsifying the migration pair and candidate queries for computing mutation scores and calibrated confidence.}
    \label{fig:approach_overview}
    \vspace{-0.5em}
\end{figure*}

To tackle the two challenges described in Section~\ref{sec: perturb_def}, we propose \toolname (\textbf{L}LM-\textbf{A}ssisted \textbf{M}utation-score-guided \textbf{T}esting).
Figure~\ref{fig:approach_overview} shows the overall workflow and Algorithm~\ref{alg:mutation_generation} gives the formal procedure.

\begin{algorithm}[!ht]
\caption{Adversarial Interleaved Table Generation and Query Mutation}
\label{alg:mutation_generation}
\begin{algorithmic}[1]

\REQUIRE $\dlct{\sqlqry}{u}_0, \dlct{\sqlqry}{v}_0$: Initial queries in dialect $u$ and $v$, \\
$\sqltbls_0$: Initial table (optional).
\ENSURE \textbf{non-equivalent} with witness $\sqltbls_i$ (early stop), or generated tables $\sqltbls_1, \ldots, \sqltbls_n$ and query mutants $\dlct{\sqlqry}{u}_1,\ldots, \dlct{\sqlqry}{u}_n$ and $\dlct{\sqlqry}{v}_1,\ldots, \dlct{\sqlqry}{v}_n$

\FOR{$i = 1$ to $n$}
    \STATE Let $T = \sqltbls_{0..i-1}$, $\dlct{\mathbf{\sqlqry}}{u} = \dlct{\sqlqry}{u}_{0..i-1}$, and $\dlct{\mathbf{\sqlqry}}{v} = \dlct{\sqlqry}{v}_{0..i-1}$
    \STATE $\sqltbls_i \gets$ \textsc{Gen\_tables}$(T, \dlct{\mathbf{\sqlqry}}{u}, \dlct{\mathbf{\sqlqry}}{v})$
    \STATE \textit{// Generate a table that kills more query mutants}
    \IF{$\exec(\sqltbls_i, \dlct{\sqlqry}{u}_0) \neq \exec(\sqltbls_i, \dlct{\sqlqry}{v}_0)$}
        \RETURN \textbf{non-equivalent} with witness $\sqltbls_i$
    \ENDIF
    \STATE $\dlct{\sqlqry}{u}_i, \dlct{\sqlqry}{v}_i \gets$ \textsc{Mutate\_query}$(T, \dlct{\mathbf{\sqlqry}}{u}, \dlct{\mathbf{\sqlqry}}{v})$
    \STATE \textit{// Generate a query killed by as few tables as possible}
\ENDFOR

\STATE \hrulefill
\STATE \textbf{Function} \textsc{Gen\_tables}$(T, \dlct{\mathbf{\sqlqry}}{u}, \dlct{\mathbf{\sqlqry}}{v})$
\STATE \hspace{\algorithmicindent} $T_{cand} \gets$ \textsc{LLM\_Table\_Gen}$(T, \dlct{\mathbf{\sqlqry}}{u}, \dlct{\mathbf{\sqlqry}}{v})$
\STATE \hspace{\algorithmicindent} \textbf{return} $\arg\max_{\sqltbls \in T_{cand}}$ $\muscore(T \cup \{\sqltbls\}, \dlct{\mathbf{\sqlqry}}{u}) + \muscore(T \cup \{\sqltbls\}, \dlct{\mathbf{\sqlqry}}{v})$
\STATE \hspace{\algorithmicindent} \textit{// return the candidate that has the highest mutation score, with tie break using the mutation score of $\sqltbls_i$ itself}

\STATE \hrulefill
\STATE \textbf{Function} \textsc{Mutate\_query}$(T, \dlct{\mathbf{\sqlqry}}{u}, \dlct{\mathbf{\sqlqry}}{v})$
\STATE \hspace{\algorithmicindent} $\dlct{\sqlqry}{u}_{cand} \gets$ \textsc{LLM\_query\_Gen}$(T, \dlct{\mathbf{\sqlqry}}{u}, u)$
\STATE \hspace{\algorithmicindent} $\dlct{\sqlqry}{v}_{cand} \gets$ \textsc{LLM\_query\_Gen}$(T, \dlct{\mathbf{\sqlqry}}{v}, v)$
\STATE \hspace{\algorithmicindent} Select $\dlct{\sqlqry}{u} \in \dlct{\sqlqry}{u}_{cand}$ killed by fewest tables. Select $\dlct{\sqlqry}{v}$ using the same criteria
\STATE \hspace{\algorithmicindent} \textbf{return} $\dlct{\sqlqry}{u}, \dlct{\sqlqry}{v}$

\end{algorithmic}
\end{algorithm}







Given a migration pair $(\dlct{\schema}{u}, \dlct{\sqlqry}{u})$ and $(\dlct{\schema}{v}, \dlct{\sqlqry}{v})$, \toolname iteratively generates test data and query mutants.
The loop produces two outputs: 1) a test suite of data instances $\sqltbls_1, \ldots, \sqltbls_n$ for detecting non-equivalence, and 2) query mutants $\dlct{\sqlqry}{u}_1,\ldots$ \\ $, \dlct{\sqlqry}{u}_n$, $\dlct{\sqlqry}{v}_1,\ldots, \dlct{\sqlqry}{v}_n$ for computing mutation scores and calibrated confidence.
The approach involves two components:
\begin{itemize}
    \item \textbf{Table generator}: produces query-aware data instances guided by mutation scores, selecting data that \emph{kills} the most query mutants.
    \item \textbf{Query generator}: produces mutants that serve as adequacy criteria. Mutants killed by fewer data instances indicate under-explored regions of the behavioral space.
\end{itemize}

At each iteration (Algorithm~\ref{alg:mutation_generation}):
\textbf{Step \circled{1}}: The LLM generators produce candidate pools of data instances and query mutants (Sec.~\ref{sec: approach_llm}).
\textbf{Step \circled{2}}: Each newly generated data instance is executed against the source and target queries. If results differ, \toolname early stops and immediately reports \textbf{non-equivalent} with the witnessing critical test.
\textbf{Step \circled{3}}: Mutation scores guide selection of the best candidates from each pool (Sec.~\ref{sec: mutation_sel}).
\textbf{Step \circled{4}}: The mutation kill matrix (which tables kill which mutants) and the selected candidates are fed back as context for the next iteration, enabling the LLM to target under-explored regions of the behavioral space.
This addresses Challenge~1.

To address Challenge~2, \toolname calibrates a confidence estimate from the final mutation score.
If the mutation score exceeds a threshold, the pair is reported as likely equivalent with an estimated false negative risk; otherwise, it is flagged for manual inspection.
The choice of threshold trades off between false negatives (missed bugs) and false positives (equivalent pairs unnecessarily flagged for manual review, increasing inspection effort).
The threshold provides a directional estimate of the false negative rate, though as we show empirically, a gap between estimated and true FNR exists (Sec.~\ref{sec: mutation_conf}).

\paragraph{Why LLMs enable mutation-score-guided testing.}
The idea of using mutation scores to guide test generation is classical~\cite{demillo1978}, but traditionally impractical for SQL because rule-based mutators apply fixed syntactic templates~\cite{mu1} and cannot generate semantically diverse mutants tailored to cross-dialect differences.
LLMs change this because they can generate contextually aware mutants targeting specific semantic blind spots (e.g., NULL-handling edge cases, dialect-specific coercion rules).

\subsection{LLM Generators for Tables and Queries}
\label{sec: approach_llm}
We design LLM prompts informed by the existing literature on mutation testing of database applications~\cite{mu1,mu2,mu3}.
These prompts encode domain-specific mutation operators that guide the LLM toward generating diverse and semantically meaningful test inputs.

\paragraph{Table generator}
The system prompt for the LLM table generator encodes 54 data generation strategies organized into 10 categories.
For instance, the \emph{Data Value Strategies} category includes modifications such as including NULL values, ensuring non-null values, using type-boundary values.
Other categories cover referential integrity edge cases, type coercion boundaries, cardinality variations, and string encoding boundaries.

\paragraph{Query generator}
The system prompt for the LLM query generator encodes 61 mutation operators organized into 11 categories.
For instance, the \emph{SQL Clause Mutation Operators} category includes replacing, adding, or removing columns in the SELECT clause, changing join type among INNER, LEFT, RIGHT, FULL, and modifying or removing WHERE predicates.
Other categories target aggregation semantics, subquery transformations, NULL-handling logic, and dialect-specific constructs.

\paragraph{Prompt context}
Beyond the static mutation operator catalogs, both generators receive dynamic context in their user prompts:
1) the table schemas $\dlct{\schema}{u}$ and $\dlct{\schema}{v}$,
2) previously generated data instances and query mutants from earlier iterations, and
3) the mutation kill matrix, a binary matrix \texttt{matrix[i][j][k]} indicating whether table $i$ kills query mutant $k$ of dialect $j$.
The kill matrix enables the LLM to identify which mutants remain unkilled and which tables have low marginal contribution, guiding it to target under-explored regions of the behavioral space.
Figures~\ref{fig:prompt_table} and~\ref{fig:prompt_query} in Appendix~\ref{sec:prompts} show excerpted system and user prompts for both generators.

\subsection{Mutation Testing}
\label{sec: mutation_testing}
Mutation testing~\cite{mu1,demillo1978} is a well-established technique for designing new software tests and evaluating the quality of existing test suites.
The \emph{coupling hypothesis}~\cite{offutt1992coupling} provides its theoretical foundation: tests that detect simple faults are also sensitive to more complex faults, because complex faults are coupled to simple ones.
Traditional mutation testing modifies a program in small, syntactically valid ways to produce \emph{mutants}; a test suite is considered effective if it can distinguish the mutants from the original.
In our setting, we apply this principle to SQL queries: we generate mutated queries and use data instances to distinguish them from the original.

Formally, if a data instance $\sqltbls$ causes a difference in execution results between the original query $\sqlqry$ and a mutant $\sqlqry'$---that is, $\exec(\sqltbls,\sqlqry)\neq \exec(\sqltbls,\sqlqry')$---we say the data instance \emph{kills} the mutant.
A test suite $\{\sqltbls_1, \ldots, \sqltbls_n\}$ is measured by its \emph{mutation score}: the fraction of mutants killed by at least one data instance.
Formally, the mutation score $\muscore(\sqltbls_1, \ldots, \sqltbls_n, \sqlqry_1,\ldots, \sqlqry_n)$ is defined as 
\begin{align}\quad \frac{|\{i\in[n]\mid \exists j\in [n].\ \exec(\sqltbls_j,\sqlqry)\neq \exec(\sqltbls_j,\sqlqry_i)\}|}{n},
\end{align}
where $\sqlqry$ is the original query and $[n]=\{1,\ldots,n\}$.
A high mutation score indicates that the test suite exercises diverse query behaviors and is more likely to detect semantic discrepancies between equivalent-looking queries.

The mutation score serves two roles in \toolname.
First, it guides candidate selection (Sec.~\ref{sec: mutation_sel}): among LLM-generated candidates, we select those that maximize or challenge the current mutation score.
Second, it enables confidence calibration (Sec.~\ref{sec: mutation_conf}): we empirically establish a mutation score threshold above which a passing migration pair can be reported as equivalent with estimated false negative risk.

\subsubsection{Candidate Selection}
\label{sec: mutation_sel}
\paragraph{Selection of data instances ($\sqltbls$)}
The LLM table generator produces a pool of candidate data instances $T_{cand}$.
As shown in the \textsc{Gen\_Tables} function of Algorithm~\ref{alg:mutation_generation}, we select the candidate that maximizes the sum of mutation scores across both dialect-specific mutant sets.
Ties are broken by the mutation score computed on the candidate alone.
The rationale is greedy quality maximization: the selected instance is the one whose addition to the test suite kills the most previously-surviving mutants, thereby maximally improving test suite diversity.

\paragraph{Selection of query mutants ($\sqlqry$)}
The LLM query generator produces candidate mutant pools $\dlct{\sqlqry}{u}_{cand}$ and $\dlct{\sqlqry}{v}_{cand}$ for each dialect.
As shown in the \textsc{Mutate\_Query} function of Algorithm~\ref{alg:mutation_generation}, we select the mutant killed by the fewest data instances in the current test suite.
The rationale is adversarial difficulty: the selected mutant best evades the current test suite, and thus drives the table generator to produce more discriminating inputs in the next iteration.

We note that equivalent mutants, mutants semantically identical to the original, which no test can kill, are a well-known challenge in mutation testing.
While this paper does not aim to solve the equivalent mutant problem in general, we observe empirically that LLMs generate predominantly non-equivalent mutants in the SQL domain, likely because SQL's declarative semantics make most syntactic changes produce observable behavioral differences on appropriate inputs.

\subsubsection{Confidence Calibration}
\label{sec: mutation_conf}
Software testing shows the \emph{presence} of non-equivalence but cannot prove equivalence.
For migration pairs that pass all generated test cases, \toolname must decide whether to report them as equivalent or as unknown.
We resolve this through \emph{confidence calibration}: we estimate a mutation score threshold $\threshold_{\muscore}$ corresponding to a user-specified acceptable false negative rate $p$.
If the test suite's mutation score exceeds $\threshold_{\muscore}$, \toolname reports the pair as equivalent; otherwise, it defers to human review.

The calibration works by enumerating subsets of the test suite, computing each subset's mutation score and empirical false negative rate (the fraction of known non-equivalent pairs it fails to kill), and finding the largest score at which the average FNR remains below $p$.
Since estimates from a single pair may be noisy, we aggregate across multiple migration pairs.
Algorithm~\ref{alg:mutation_threshold} gives the formal procedure.

\begin{algorithm}[t]
\caption{Computing Mutation Score Threshold}
\label{alg:mutation_threshold}
\begin{algorithmic}[1]

\REQUIRE Tests $T = \{\sqltbls_1, \ldots, \sqltbls_n\}$, source queries $\dlct{\mathbf{\sqlqry}}{u} = \{\dlct{\sqlqry}{u}_0, \dlct{\sqlqry}{u}_1,\ldots, \dlct{\sqlqry}{u}_n\}$, target queries $\dlct{\mathbf{\sqlqry}}{v} = \{\dlct{\sqlqry}{v}_0, \dlct{\sqlqry}{v}_1,\ldots, \dlct{\sqlqry}{v}_n\}$, false negative threshold $p$
\ENSURE Mutation score threshold $\threshold_{\muscore}$

\STATE \textit{// Collect all non-equivalent query pairs killed by test suite}
\STATE $\mathcal{N} \gets \{(\dlct{\sqlqry}{u}_i, \dlct{\sqlqry}{u}_j) \mid i < j \land T \text{ kills } (\dlct{\sqlqry}{u}_i, \dlct{\sqlqry}{u}_j)\}$
\STATE \hspace{2.8em} $\cup \{(\dlct{\sqlqry}{v}_i, \dlct{\sqlqry}{v}_j) \mid i < j \land T \text{ kills } (\dlct{\sqlqry}{v}_i, \dlct{\sqlqry}{v}_j)\}$

\STATE $M \gets []$
\FOR{each subset $S \subseteq T$}
    \STATE $\muscore_S \gets$ mutation score of $S$
    \STATE $p_S \gets \frac{|\{(x, y) \in \mathcal{N} \mid S \text{ does not kill } (x, y)\}|}{|\mathcal{N}|}$
    \STATE Append $(\muscore_S, p_S)$ to $M$
\ENDFOR

\STATE Let $M_{\geq\mu} = \{(\mu', p') \in M \mid \mu' \geq \mu\}$
\STATE $\mathrm{AvgFNR}(\mu) \gets \frac{1}{|M_{\geq\mu}|}\sum_{(\mu', p') \in M_{\geq\mu}} p'$
\RETURN $\threshold_{\muscore} \gets \max\{ \mu \mid (\mu, \cdot) \in M,\ \mathrm{AvgFNR}(\mu) \leq p \}$

\end{algorithmic}
\end{algorithm}

The algorithm collects all non-equivalent query pairs that the full test suite can kill, then enumerates subsets $S \subseteq T$, computing each subset's mutation score and empirical FNR.
The threshold is the largest score $\mu$ for which the average FNR among entries with score $\geq \mu$ does not exceed the target $p$.
\section{Evaluation}
\label{sec:eval}

We evaluate \toolname on three cross-dialect SQL migration benchmarks to answer:
\begin{itemize}
    \item \textbf{RQ1}: How effective is mutation-score-guided testing at detecting non-equivalent migration pairs?
    \item \textbf{RQ2}: What is the cost-effectiveness trade-off of different configurations?
    \item \textbf{RQ3}: Can the mutation score be calibrated as a confidence metric for equivalence decisions?
\end{itemize}

\subsection{Experimental Setup}

\paragraph{Datasets.}
We use three benchmarks spanning different SQL dialect pairs (detailed descriptions in the Appendix):
\textbf{BIRDTrans} (461 MySQL$\to$PostgreSQL pairs) and \textbf{BUTTERTrans} (136 PostgreSQL$\to$DuckDB pairs), both from DL-Bench~\cite{dlbench_paper}, and \textbf{BIRDSpider} (438 SQLite$\to$PostgreSQL pairs) constructed with a rule-based schema translator.
All DLBench pairs are labeled equivalent by single-execution validation on fixed test data; as we show, our testing discovers latent non-equivalences among these ``equivalent'' labels.

\paragraph{Database Infrastructure and Models.}
We run MySQL~8.0 and PostgreSQL~15 in Docker containers, and DuckDB~1.3 in-memory without a Docker container.
We use two LLMs via Amazon Bedrock: Claude Sonnet 4.6 (\$3/MTok input, \$15/MTok output) and Claude Opus 4.6 (\$15/MTok input, \$75/MTok output)~\cite{claude_pricing}.
All LLM calls use the provider's default decoding parameters (temperature and top-$p$); we do not tune sampling settings.

\paragraph{Configurations.}
We denote each configuration as $(t, q)$ where $t$ is the number of additional generated tables and $q$ is the number of query mutants beyond the initial seed.
The maximal total number of LLM calls per query pair is $t + 2q + 1$ (one seed call, $t$ table generation calls, and $q$ query mutant generation calls per dialect).
For candidate selection, we set the candidate size that LLM generates per iteration to 2 and we keep all syntactically correct queries or tables generated in previous iterations in the pool.
We also set the retry time to 3 with feedback for LLM to generate syntactically correct and executable tables and queries.
On a sample of generation requests across all configurations, the LLM produced a syntactically valid, executable table or query on the first attempt in roughly 98.7\% of cases; only about 1.3\% required a re-prompt within the 3-retry budget (per-configuration range 0.4--5.7\%).



Note that table generation with zero query mutants is not random fuzzing because the LLM receives both the schema and the query under test, enabling it to generate \emph{query-aware} test data that targets relevant behavioral differences.
We refer to this as \emph{query-aware table generation} to distinguish it from fuzzing.

\paragraph{Metrics.}
We frame the detection task as a binary classification problem.
The \emph{positive class} consists of non-equivalent pairs that are true migration bugs; the \emph{negative class} consists of equivalent pairs.
We report False Negative Rate (FNR) for all research questions and additionally False Positive Rate (FPR) in RQ3 to evaluate the calibration trade-off.

Since DLBench pairs lack ground-truth non-equivalence labels, we approximate the oracle set $\mathcal{N}$ as the union of all pairs detected as non-equivalent across \emph{all} configurations and models.
This is a lower bound; there may be additional non-equivalences that no configuration detects, so our FNR estimates are optimistic.
Items where the LLM fails to produce valid tables are assigned mutation score $\mu = 0$ and predicted as equivalent for FNR computation.

\subsection{RQ1: Effectiveness of Mutation-Score-Guided Testing}
\label{sec:rq1}

Table~\ref{tab:rq1} presents FNR across all three datasets for each configuration.
The oracle positive sizes are 70 and 44 for BIRDTrans and BUTTERTrans, respectively. The positive sizes of BIRDSpider is 98, consisting of 35 genuine positives and 63 oracle positives.

\begin{table}[t]
\caption{False Negative Rate (\%) and cost (\$/query) across three datasets. The \colorbox{gray!20}{Avg} columns average across datasets. Best per-model FNR results are \textbf{bolded}.}
\label{tab:rq1}
\vspace{-0.5em}
\centering
\small
\resizebox{0.9\columnwidth}{!}{
\begin{tabular}{@{}ll@{\hskip 4pt} cc@{\hskip 6pt} cc@{\hskip 6pt} cc@{\hskip 6pt} cc@{}}
\toprule
 & & \multicolumn{2}{c}{BIRDTrans} & \multicolumn{2}{c}{BUTTERTrans} & \multicolumn{2}{c}{BIRDSpider} & \multicolumn{2}{c}{\cellcolor{gray!20}Average} \\
\cmidrule(lr){3-4} \cmidrule(lr){5-6} \cmidrule(lr){7-8} \cmidrule(lr){9-10}
Model & Config & FNR & \$/q & FNR & \$/q & FNR & \$/q & \cellcolor{gray!20}FNR & \cellcolor{gray!20}\$/q \\
\midrule
Sonnet & $(0,0)$ & 64.3 & 0.09 & 22.7 & 0.06 & 87.8 & 0.09 & \cellcolor{gray!20}58.3 & \cellcolor{gray!20}0.08 \\
Sonnet & $(1,0)$ & 41.4 & 0.18 & 11.4 & 0.08 & 64.3 & 0.17 & \cellcolor{gray!20}39.0 & \cellcolor{gray!20}0.14 \\
Sonnet & $(2,0)$ & 37.1 & 0.27 & 18.2 & 0.11 & 48.0 & 0.25 & \cellcolor{gray!20}34.4 & \cellcolor{gray!20}0.21 \\
Sonnet & $(3,0)$ & 21.4 & 0.36 & 18.2 & 0.13 & \textbf{27.6} & 0.35 & \cellcolor{gray!20}22.4 & \cellcolor{gray!20}0.28 \\
Sonnet & $(4,0)$ & 21.4 & 0.45 & 9.1 & 0.15 & 29.6 & 0.43 & \cellcolor{gray!20}\textbf{20.0} & \cellcolor{gray!20}0.34 \\
Sonnet & $(2,1)$ & 35.7 & 0.39 & 15.9 & 0.14 & 45.9 & 0.36 & \cellcolor{gray!20}32.5 & \cellcolor{gray!20}0.30 \\
Sonnet & $(3,2)$ & 38.6 & 0.62 & \textbf{6.8} & 0.20 & 46.9 & 0.69 & \cellcolor{gray!20}30.8 & \cellcolor{gray!20}0.50 \\
Sonnet & $(4,3)$ & 30.0 & 0.86 & 22.7 & 0.28 & 45.9 & 0.95 & \cellcolor{gray!20}32.9 & \cellcolor{gray!20}0.70 \\
\midrule
Opus & $(0,0)$ & 61.4 & 0.15 & 34.1 & 0.08 & 81.6 & 0.14 & \cellcolor{gray!20}59.0 & \cellcolor{gray!20}0.12 \\
Opus & $(4,0)$ & \textbf{14.3} & 0.74 & 20.5 & 0.25 & 50.0 & 0.72 & \cellcolor{gray!20}28.3 & \cellcolor{gray!20}0.57 \\
Opus & $(4,3)$ & 17.1 & 2.06 & 13.6 & 0.58 & 48.0 & 1.59 & \cellcolor{gray!20}26.2 & \cellcolor{gray!20}1.41 \\
\bottomrule
\end{tabular}}
\vspace{-0.5em}
\end{table}

\textbf{Finding 1: Additional generated tables provide substantial lift over seed-only generation.}
The baseline $(0,0)$ achieves an average FNR of 58.3\% (Sonnet) and 59.0\% (Opus) with a single LLM call, meaning more than half of true non-equivalences escape detection.
Adding just one additional table $(1,0)$ already reduces the average FNR to 39.0\%, a 19.3 percentage point improvement.
The gains continue through $(3,0)$ (avg FNR 22.4\%) and $(4,0)$ (avg FNR 20.0\%), with diminishing returns beyond 3 tables.
This pattern holds consistently across all three datasets: on BIRDTrans, FNR drops from 64.3\% to 21.4\%; on BUTTERTrans, from 22.7\% to 9.1\%; on BIRDSpider, from 87.8\% to 29.6\%.
The practical implication is that even a modest budget of 4 LLM calls per query pair (at \$0.34 average) catches 80\% of detectable non-equivalences.

\textbf{Finding 2: Query mutants do not consistently improve over pure table generation.}
Configurations with query mutants (e.g., $(2,1)$, $(3,2)$, $(4,3)$) produce mixed results when compared with pure table generation at the same number of generated tables.
\begin{figure}[t]
    \centering
    \includegraphics[width=0.8\columnwidth]{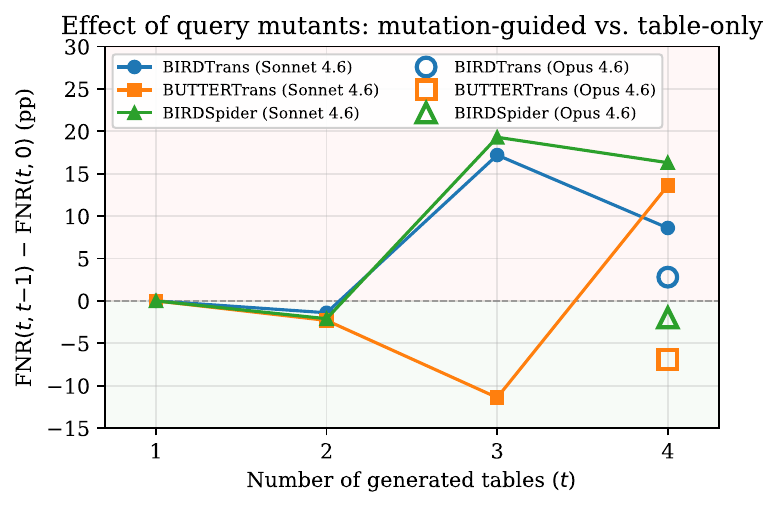}
    \caption{Effect of query mutants: $\text{FNR}(t, t{-}1) - \text{FNR}(t, 0)$ in percentage points. Values above zero indicate query mutants \emph{hurt}; below zero indicates they \emph{help}.}
    \label{fig:rq1_scaling}
    \vspace{-0.5em}
\end{figure}
Figure~\ref{fig:rq1_scaling} compares mutation-guided testing against query-aware table generation directly by plotting the FNR difference $\text{FNR}(t, t{-}1) - \text{FNR}(t,0)$.
At $t=2$, query mutants provide a small but consistent benefit across all datasets (1--3 percentage points below zero).
However, at $t \geq 3$, the picture reverses: on BIRDTrans and BIRDSpider, adding query mutants \emph{increases} FNR by 8--19 percentage points compared to using the same budget for additional tables.
The exception is BUTTERTrans at $t=3$, where Sonnet 4.6 $(3,2)$ achieves the overall best FNR of 6.8\%, 11.4 points below $(3,0)$.
For Opus 4.6 at $t=4$, the effect is smaller and dataset-dependent: query mutants slightly hurt on BIRDTrans (+2.8 pp) but help on BUTTERTrans ($-6.9$ pp) and BIRDSpider ($-2.0$ pp).

\textbf{Finding 3: Opus 4.6 outperforms Sonnet 4.6 on BIRDTrans but not on other datasets.}
On BIRDTrans, Opus 4.6 $(4,0)$ achieves FNR=14.3\%, a 7.1 percentage point improvement over Sonnet's best of 21.4\%.
This advantage is specific to BIRDTrans, where the dominant non-equivalence types (case sensitivity accounting for $\sim$25/70 items, date function translation for $\sim$20/70) require nuanced cross-dialect reasoning.
On BUTTERTrans, Sonnet 4.6 $(3,2)$ achieves 6.8\% FNR while Opus 4.6 $(4,3)$ achieves only 13.6\%.
On BIRDSpider, Sonnet 4.6 $(3,0)$ achieves 27.6\% vs Opus 4.6 $(4,0)$ at 50.0\%.
This suggests that a stronger model helps only when the non-equivalences require complex semantic reasoning; for more systematic behavioral differences (NULL propagation, type casting), the cheaper model is sufficient.

\textbf{Finding 4: FNR does not decrease monotonically with more iterations.}
Due to LLM non-determinism, adding iterations can increase FNR in a single run.
As shown by the Sonnet results on BUTTERTrans, the FNR of configuration $(4,3)$ is 22.7\% compared to $(3,2)$'s 6.8\%, a degradation of 15.9 percentage points.
Similarly, on BIRDSpider, $(3,0)$ achieves 27.6\% while $(4,0)$ achieves 29.6\%.
This non-monotonicity arises because each LLM call generates different data non-deterministically and indicates that parallel test-time scaling would be a promising future direction~\cite{testscaling}.

\textbf{Root causes and dataset difficulty.}
Dataset difficulty varies significantly across the three benchmarks.
BUTTERTrans (best FNR 6.8\%) is the easiest because its non-equivalent instances stem from systematic behavioral differences between PostgreSQL and DuckDB (NULL propagation in \texttt{||} vs \texttt{concat()}, hex case, timezone handling) that are relatively easy to trigger with diverse data.
BIRDSpider (best FNR 27.6\%) is the hardest because its non-equivalences involve subtle interactions between SQLite and PostgreSQL semantics: NULL ordering in \texttt{ORDER BY ... LIMIT 1} queries, numeric precision differences in aggregations that affect tie-breaking, and GROUP BY strictness requiring all non-aggregated columns.
These require very specific data patterns (e.g., NULL values in sort columns combined with LIMIT) that are harder for the LLM to generate without explicit domain knowledge.
BIRDTrans falls in between (best FNR 14.3\% with Opus 4.6), with case sensitivity being the dominant cause ($\sim$36\% of detected non-equivalences).
Table~\ref{tab:rootcauses} (Appendix~\ref{sec:rootcauses}) categorizes the non-equivalences detected across all three datasets via manual inspection.

\subsection{RQ2: Cost-Effectiveness}
\label{sec:rq2}

\begin{figure}[t]
    \centering
    \includegraphics[width=0.7\columnwidth]{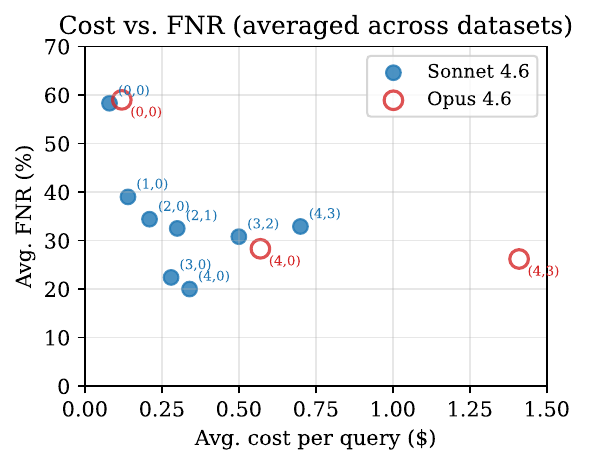}
    \vspace{-0.5em}
    \caption{Cost-effectiveness (averaged across all three datasets). Avg.\ cost per query vs.\ avg.\ FNR. Each point is labeled with its $(t,q)$ configuration. Lower-left is better.}
    \label{fig:rq2_cost}
    \vspace{-0.5em}
\end{figure}

Figure~\ref{fig:rq2_cost} plots FNR against cost per query for all configurations averaged across all three datasets. Table~\ref{tab:rq1} shows detailed cost per query.

\textbf{Finding 5: Pure query-aware table generation dominates the Pareto frontier.}
Comparing configurations at the same LLM budget, pure table generation $(t,0)$ with Sonnet 4.6 consistently achieves equal or lower FNR at lower cost than mutation-guided configurations.
As shown in Figure~\ref{fig:rq2_cost}(a), the Sonnet 4.6 $(0,0)$, $(2,0)$, $(3,0)$ and $(4,0)$ configurations form the Pareto-optimal points in the cost-FNR space.

\textbf{Finding 6: Opus 4.6 is cost-effective only for complex non-equivalences.}
On BIRDTrans, Opus 4.6 $(4,0)$ at \$0.74/query achieves 14.3\% FNR, which is 7.1 percentage points lower than Sonnet's best (21.4\% at \$0.45/query).
The 64\% cost increase buys a meaningful 33\% relative FNR reduction on this dataset.
However, on BUTTERTrans and BIRDSpider, Opus does not improve over Sonnet (avg FNR 28.3\% vs 20.0\%), making the additional cost unjustified for these dialect pairs.
The practical recommendation is using Opus 4.6 for migrations where the dialect pair involves complex semantic differences that benefit from stronger reasoning.

\subsection{RQ3: Mutation Score Calibration}
\label{sec:rq3}

We evaluate whether the mutation score can serve as a confidence metric for the equivalence verdict.
Given the $(4,3)$ configuration, each pair that passed mutation-score-guided testing receives a mutation score $\mu \in \{0, 1/6, 2/6, \ldots, 1\}$. The denominator is six because we generate three query mutants for two SQL dialects each. 
For a threshold $\tau$: pairs with $\mu < \tau$ are \emph{flagged} (predicted non-equivalent); pairs with $\mu \geq \tau$ are \emph{released} (predicted equivalent).
We also reported the estimated FNR that can be derived from Algorithm~\ref{alg:mutation_threshold} according to the mutation score.

We evaluate two scenarios. 1) \emph{Cross-dataset transfer}: Train on BUTTERTrans oracle-EQ items, evaluate on BIRDTrans. Table~\ref{tab:calibration_cross} shows results. 2) \emph{In-distribution}: Train/test split on BIRDTrans at 20/80, 50/50, and 80/20 ratios (10 random repeats). Table~\ref{tab:calibration_indist} shows results for the 50/50 split. 20/80 and 80/20 splits share similar results with the 50/50 split and are reported in Appendix.

\begin{table}[t]
\caption{Mutation score calibration. Left: cross-dataset (train: BUTTERTrans $\to$ eval: BIRDTrans). Right: in-distribution (BIRDTrans 50/50 split, 10 repeats). $\mu=0$ releases all pairs not rejected by mutation testing; $\mu>0$ adds threshold-based flagging.}
\label{tab:calibration_cross}
\label{tab:calibration_indist}
\vspace{-0.5em}
\centering
\small
\resizebox{0.9\columnwidth}{!}{
\begin{tabular}{lccc|ccc}
\toprule
 & \multicolumn{3}{c|}{Cross-dataset} & \multicolumn{3}{c}{In-distribution} \\
$\mu$ & Est.\ FNR & FNR & FPR & Est.\ FNR & FNR & FPR \\
\midrule
\multicolumn{7}{l}{\textit{Sonnet 4.6 $(4,3)$}} \\
0 & 42.4\% & 30.0\% & 0\% & 29.5\% & 30.2\% & 0\% \\
1/6 & 13.1\% & 30.0\% & 14.1\% & 17.5\% & 30.2\% & 14.5\% \\
2/6 & 9.2\% & 30.0\% & 27.6\% & 13.7\% & 30.2\% & 28.6\% \\
3/6 & 4.8\% & 30.0\% & 46.6\% & 10.9\% & 30.2\% & 47.7\% \\
4/6 & 2.8\% & 24.3\% & 61.9\% & 7.7\% & 25.5\% & 61.6\% \\
5/6 & 1.3\% & 21.4\% & 80.3\% & 5.8\% & 23.2\% & 79.9\% \\
1.0 & 0.2\% & 12.9\% & 92.3\% & 5.5\% & 13.7\% & 92.3\% \\
\midrule
\multicolumn{7}{l}{\textit{Opus 4.6 $(4,3)$}} \\
0 & 38.7\% & 17.1\% & 0\% & 26.5\% & 18.5\% & 0\% \\
1/6 & 16.0\% & 17.1\% & 12.5\% & 17.9\% & 18.5\% & 12.5\% \\
2/6 & 12.5\% & 17.1\% & 15.6\% & 14.3\% & 18.5\% & 15.4\% \\
3/6 & 9.8\% & 17.1\% & 24.0\% & 11.0\% & 18.5\% & 23.8\% \\
4/6 & 7.0\% & 17.1\% & 37.1\% & 8.0\% & 16.3\% & 37.0\% \\
5/6 & 5.7\% & 14.3\% & 56.8\% & 5.6\% & 14.5\% & 56.2\% \\
1.0 & 2.7\% & 11.4\% & 78.3\% & 4.1\% & 12.4\% & 76.9\% \\
\bottomrule
\end{tabular}}
\vspace{-0.5em}
\end{table}


\begin{figure}[t]
    \centering
    \includegraphics[width=0.7\columnwidth]{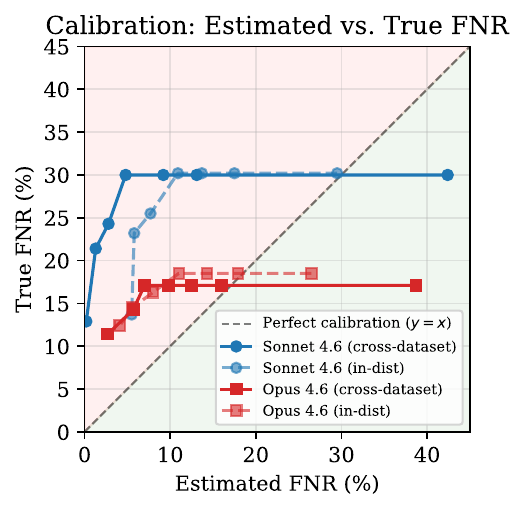}
    \vspace{-0.5em}
    \caption{Calibration gap: estimated FNR vs.\ true FNR at each $\mu$ threshold. The red region (above $y{=}x$) indicates underestimation where true risk exceeds the prediction; the green region (below $y{=}x$) indicates conservative overestimation.}
    \label{fig:rq3_calibration}
    \vspace{-0.5em}
\end{figure}

\textbf{Finding 7: A calibration gap exists, but is directionally useful.}
Estimated FNR from training consistently underestimates the actual FNR, as shown in Figure~\ref{fig:rq3_calibration} where all $\mu>0$ data points fall in the underestimation region above the $y=x$ diagonal.
Table~\ref{tab:calibration_gap} quantifies the average absolute gap $|\text{Est.\ FNR} - \text{True FNR}|$ across all $\mu$ thresholds.
Opus achieves roughly half the calibration error of Sonnet 4.6: 8.9 pp (cross-dataset) and 6.5 pp (in-distribution) vs Sonnet 4.6's 18.5 pp and 13.2 pp.
The gap arises because the calibration is trained on mutation pairs that may not fully represent the difficulty distribution of real non-equivalences, which implies that Opus 4.6 can generate more diverse query mutant than Sonnet 4.6.

\begin{table}[t]
\caption{Average calibration gap: mean $|\text{Est.\ FNR} - \text{True FNR}|$ (percentage points) across all $\mu$ thresholds.}
\label{tab:calibration_gap}
\vspace{-0.5em}
\centering
\small
\begin{tabular}{lcc}
\toprule
 & Cross-dataset & In-distribution \\
\midrule
Sonnet 4.6 & 18.5 pp & 13.2 pp \\
Opus 4.6 & 8.9 pp & 6.5 pp \\
\bottomrule
\end{tabular}
\vspace{-0.5em}
\end{table}

\textbf{Finding 8: Cross-dataset transfer works for Opus 4.6 but not Sonnet 4.6.}
Opus 4.6's calibration trained on BUTTERTrans transfers well to BIRDTrans: the cross-dataset gap (8.9 pp) is only 2.4 pp larger than the in-distribution gap (6.5 pp).
Visually, this is confirmed in Figure~\ref{fig:rq3_calibration} where the two red lines (Opus 4.6 cross-dataset and in-distribution) track each other closely.
In contrast, Sonnet's cross-dataset gap (18.5 pp) is 5.3 pp larger than its in-distribution gap (13.2 pp), with particularly poor transfer at $\mu \geq 3/6$ where the estimated FNR drops below 5\% while the true FNR remains above 30\%.
This means Opus 4.6 calibration can be reused across dialect pairs, while Sonnet 4.6 requires per-dataset calibration data.

\textbf{Finding 9: High mutation score does not guarantee equivalence because the mutation space and the bug space do not coincide.}
On BIRDTrans, 9 out of 70 true non-equivalences (12.9\%) achieve $\mu = 1.0$ under Sonnet, meaning the generated tables distinguish every synthetic query mutant from the original yet still miss the real bug.
A high $\mu$ indicates only that the seed data is adequate for mutant discrimination, but not necessarily leads to non-equivalence discrimination.
To quantify the effect, we diagnosed all $\mu=1.0$ misses: 15 distinct oracle items (union over both models; 12 on BIRDTrans and 3 on BUTTERTrans, with BIRDSpider contributing none).
Of these, 12/15 (80\%) are \emph{literal-guarded, value-specific} bugs: the query's \texttt{WHERE} clause pins exact literal constants (a string \texttt{=}/\texttt{IN} value, a date, or a precision magnitude) that the non-equivalence-triggering row must simultaneously satisfy.
The mutation operators vary the structure, e.g., inserting NULLs, duplicating rows, altering cardinalities, pushing dates to year boundaries, which suffices to kill synthetic mutants ($\mu=1.0$), but they rarely reconstruct the exact literal tuple, a region of near-zero measure under structural fuzzing.

The majority of false negatives are string-equality filters that diverge exactly like the case-sensitivity bug in Example~\ref{exp: in_eq_ex1}.
Example~\ref{exp:mu1_miss} shows an instance caused by date-arithmetic bug.
The source's \texttt{UNIX\_TIMESTAMP} is rewritten to PostgreSQL's \texttt{EXTRACT(EPOCH FROM \ldots)}; the two agree for ordinary dates but diverge at the Unix epoch boundary (\texttt{1970-01-01}), where the engines compute different second offsets for a bare \texttt{DATE}.
Detection requires a row whose dates straddle the epoch; Sonnet $(4,3)$ reached $\mu=1.0$ using only modern dates (2020--2023) whose offsets agree, so the boundary row was never generated, whereas a configuration that happened to generate one detected the item.

\begin{example}[A $\mu{=}1.0$ false negative (date arithmetic at the epoch boundary)]
\label{exp:mu1_miss}
The pair counts urgent orders shipped exactly one day after ordering (over tables \texttt{lineitem} and \texttt{orders}):
\begin{tcolorbox}[colback=blue!3, colframe=blue!30, title=MySQL ($\dlct{\sqlqry}{u}$), boxsep=1pt, left=3pt, right=3pt, top=1pt, bottom=1pt, toptitle=1pt, bottomtitle=1pt]
\footnotesize
\texttt{SELECT COUNT(T2.o\_orderkey)}\\
\texttt{FROM lineitem AS T1 JOIN orders AS T2}\\
\texttt{~~ON T2.o\_orderkey = T1.l\_orderkey}\\
\texttt{WHERE (UNIX\_TIMESTAMP(T1.l\_shipdate) / 86400 + 2440587.5)}\\
\texttt{~~- (UNIX\_TIMESTAMP(T2.o\_orderdate) / 86400 + 2440587.5) = 1}\\
\texttt{~~AND T2.o\_orderpriority = `1-URGENT'}
\end{tcolorbox}
\vspace{-1em}
\begin{tcolorbox}[colback=teal!5, colframe=teal!40, title=PostgreSQL ($\dlct{\sqlqry}{v}$), boxsep=1pt, left=3pt, right=3pt, top=1pt, bottom=1pt, toptitle=1pt, bottomtitle=1pt]
\footnotesize
\texttt{SELECT COUNT("T2"."o\_orderkey")}\\
\texttt{FROM "lineitem" AS "T1" JOIN "orders" AS "T2"}\\
\texttt{~~ON "T2"."o\_orderkey" = "T1"."l\_orderkey"}\\
\texttt{WHERE (EXTRACT(EPOCH FROM "T1"."l\_shipdate") / 86400 + 2440587.5)}\\
\texttt{~~- (EXTRACT(EPOCH FROM "T2"."o\_orderdate") / 86400 + 2440587.5) = 1}\\
\texttt{~~AND "T2"."o\_orderpriority" = `1-URGENT'}
\end{tcolorbox}
\vspace{-1em}
\begin{tcolorbox}[colback=red!3, colframe=red!30, title={\small Critical test $\sqltbls'$ that Sonnet $(4,3)$ never generated}, boxsep=1pt, left=3pt, right=3pt, top=1pt, bottom=1pt, toptitle=1pt, bottomtitle=1pt]
\footnotesize
\texttt{orders}: \texttt{(o\_orderkey=5, o\_orderdate=`1970-01-01', `1-URGENT')}\\
\texttt{lineitem}: \texttt{(l\_orderkey=5, l\_shipdate=`1970-01-02')}\\[2pt]
$\to$ MySQL: day difference $=1$, order counted\\
$\to$ PostgreSQL: epoch offsets of a bare \texttt{DATE} differ at the boundary, day difference $\neq 1$, order not counted
\end{tcolorbox}
\end{example}

This example points to a concrete improvement to our approach by seeding data from the query's own literal constants and their dialect-specific equivalence classes (case, trailing space, precision) in additional to generic structural mutations.


\subsection{Comparison with an LLM-as-Judge Baseline}
\label{sec:baseline}

A natural alternative to execution-grounded testing is to prompt an LLM directly for an equivalence verdict~\cite{llmsqlsolver}.
We implement this LLM-as-judge baseline: given a migration pair, the model classifies it as equivalent or non-equivalent (unknown verdicts are excluded).
The prompt used for this baseline is shown in Figure~\ref{fig:prompt_judge} in Appendix~\ref{sec:prompts}.
Table~\ref{tab:baseline} compares it against \toolname at the $(4,0)$ configuration, using the same oracle and denominators as Table~\ref{tab:rq1}.

\begin{table}[t]
\caption{LLM-as-judge baseline vs.\ \toolname. The judge emits an equivalence verdict without execution; \toolname reports non-equivalent only with a witnessing critical test, so its FPR is $0$ by construction. \toolname rows use the $(4,0)$ configuration. Lowest FNR per dataset is \textbf{bolded}.}
\label{tab:baseline}
\vspace{-0.5em}
\centering
\small
\resizebox{\columnwidth}{!}{
\begin{tabular}{@{}lll ccc@{}}
\toprule
Dataset & Method & Model & FNR & FPR & \$/q \\
\midrule
\multirow{4}{*}{BIRDTrans}
 & LLM-as-judge & Sonnet & \textbf{8.6} & 61.4 & 0.024 \\
 & LLM-as-judge & Opus & 52.9 & 35.3 & 0.039 \\
 & \toolname & Sonnet & 21.4 & 0.0 & 0.45 \\
 & \toolname & Opus & 14.3 & 0.0 & 0.74 \\
\midrule
\multirow{4}{*}{BUTTERTrans}
 & LLM-as-judge & Sonnet & 27.3 & 23.9 & 0.021 \\
 & LLM-as-judge & Opus & 36.4 & 17.0 & 0.043 \\
 & \toolname & Sonnet & \textbf{9.1} & 0.0 & 0.15 \\
 & \toolname & Opus & 20.5 & 0.0 & 0.25 \\
\midrule
\multirow{4}{*}{BIRDSpider}
 & LLM-as-judge & Sonnet & 77.6 & 9.4 & 0.023 \\
 & LLM-as-judge & Opus & 73.5 & 10.2 & 0.042 \\
 & \toolname & Sonnet & \textbf{29.6} & 0.0 & 0.43 \\
 & \toolname & Opus & 50.0 & 0.0 & 0.72 \\
\bottomrule
\end{tabular}}
\vspace{-0.5em}
\end{table}

\textbf{Finding 10: Execution-grounded testing yields sound verdicts that the judge cannot.}
\toolname declares a pair non-equivalent only when it finds a witnessing critical test, so every such verdict is backed by a concrete falsifying input and its FPR is $0$ by construction.
The LLM-as-judge, lacking execution grounding, produces verdicts with no witness and trades false negatives against false positives arbitrarily.
On BUTTERTrans and BIRDSpider, \toolname dominates on both axes, achieving lower FNR ($9.1\%$ vs $27.3\%$ and $29.6\%$ vs $77.6\%$ for Sonnet) at $0$ FPR; the judge misses $74$--$78\%$ of non-equivalences on BIRDSpider.
On BIRDTrans, the judge attains a lower FNR ($8.6\%$) than \toolname ($14.3\%$ with Opus), but by flagging $61.4\%$ of truly equivalent pairs as non-equivalent.
The judge is cheaper per query (\$0.02--0.04 vs \$0.15--0.74), but its verdicts are unfalsifiable: a flagged pair cannot be confirmed without inspection and a released pair carries no guarantee, whereas every \toolname non-equivalence verdict is a reproducible bug.

\section{Threats to Validity}
\label{sec:valid}

First, all datasets have noisy positive labels since ground-truth non-equivalence annotations are unavailable for DLBench.
We mitigate this by approximating the oracle as the union of all detected non-equivalences across all configurations and models; however, this remains a lower bound and true FNR may be higher than reported.
Second, results are non-deterministic due to LLM generation variability. Moreover, FNR does not decrease monotonically with more iterations, indicating that the sequential test-time scaling used in \toolname{} can be suboptimal.
We mitigate this by evaluating on a total of 1,035 query pairs across three datasets to reduce variance, though exploring parallel test-time scaling remains a promising future direction~\cite{testscaling}.
Third, BUTTERTrans contains 11 EXPLAIN queries that return engine-specific query plan text, which we exclude before evaluation as inherently non-comparable across dialects.
We use LLM-as-judge to review detected pairs and filter such cases.

\paragraph{Discussion on the first threat: oracle robustness.}
A concern with a union-of-detections oracle is that a configuration uniquely witnessing a pair inflates every other configuration's FNR (self-credit bias).
We quantify this by counting \emph{singletons} (oracle pairs witnessed by exactly one configuration).
Singletons are rare and well-distributed: 4/70 (5.7\%) on BIRDTrans, 3/44 (6.8\%) on BUTTERTrans, and 10/98 (10.2\%) on BIRDSpider, spread across 4, 3, and 5 distinct configurations respectively; no configuration is the sole witness of more than four pairs.
Let $s_c$ be the number of singletons for which configuration $c$ is the sole witness, and $N$ the total number of positive pairs (the FNR denominator).
Removing $c$ from the oracle drops only its $s_c$ singletons, which every other configuration missed by definition, so it changes another configuration's FNR by at most $s_c/N$ (the bound is reached when that configuration detects all remaining positives).
This distortion is small: with $N=98$ for BIRDSpider (63 oracle positives plus 35 hand-labeled positives) and the most singleton-heavy configuration owning four pairs, it is at most $4/98=4.1$ percentage points; on BIRDTrans and BUTTERTrans, it is at most $1/70=1.4$ and $1/44=2.3$ percentage points.
\section{Related Work}

\paragraph{LLM-assisted fuzzing and mutation testing.}
LLMs have been applied to fuzz testing~\cite{lmfuzz,covrl,gentoo} and to escaping coverage plateaus via LLM-generated seeds~\cite{codamosa}.
On the mutation side, $\mu$BERT~\cite{mubert} and LLMorpheus~\cite{llmorpheus} generate realistic mutants via pre-trained models; Wang et al.~\cite{wangllmmutation} and Garg et al.~\cite{gargcoupling} study their quality empirically; Tian et al.~\cite{tian2024emd} and Straubinger et al.~\cite{straubinger2025} use LLMs for equivalent mutant detection and scientific debugging, respectively.

For mutation-guided test generation, Harman et al.~\cite{mutationmeta} deploy the paradigm at scale at Meta; Dakhel et al.~\cite{mutestllm}, CoverUp~\cite{coverup}, and TestForge~\cite{testforge} iterate on coverage or mutation-score feedback; Barboni et al.~\cite{barboni2025} apply it to smart contracts.
Most related is AdverTest~\cite{adverstest}, which co-evolves a test agent and a mutant agent adversarially.
Our work differs in two ways: (1)~we target SQL migration equivalence with domain-specific operators for queries and table data, and (2)~we handle the case where the pair may be equivalent, requiring confidence calibration via mutation score thresholds rather than assuming bugs are present.

\paragraph{LLM-assisted database migration.}
SQLGlot~\cite{sqlglot} transpiles between dialects deterministically but has incomplete coverage.
CrackSQL~\cite{cracksql} combines rules with LLMs for cross-dialect translation.
Li and Xie~\cite{li2024sqlselect} generate test databases to re-rank candidate translations.
These works focus on \emph{producing} translations but do not verify equivalence of the output.

\paragraph{SQL equivalence checking.}
SQLSolver~\cite{sqlsolver} and Qex~\cite{qex} use SMT solving for formal equivalence proofs, but remain limited in supported SQL features.
Zhao et al.~\cite{llmsqlsolver} prompt LLMs to judge equivalence directly.
ParSEval~\cite{parseval} generates distinguishing database instances via query-plan coverage.
SQLStructEval~\cite{sqlstructeval} evaluates structural diversity of LLM-generated SQL.
Notably, all these approaches verify equivalence of queries within the \emph{same} dialect; none address cross-dialect migration where semantic differences arise from database engine-specific behaviors.
\toolname fills this gap by generating test data and query mutants adversarially across two database engines, using mutation scores to guide generation and calibrate confidence.


\section{Conclusion and Future Work}

We presented \toolname, a mutation-score-guided testing approach for detecting non-equivalent SQL migration pairs across database dialects.
\toolname uses LLMs to generate query-aware test data and query mutants in an adversarial loop, where the mutation kill matrix guides generation toward under-explored behavioral differences.
The mutation score is then calibrated to estimate the false negative risk of releasing a pair as equivalent.

Future work includes: 1)~incorporating breadth-first test-time scaling to reduce variance from LLM non-determinism, 2)~extending to schema equivalence verification, and 3)~investigating why stronger models like Opus do not consistently outperform weaker models like Sonnet across all datasets.

\newpage
\bibliographystyle{ACM-Reference-Format}
\bibliography{acmart}

\appendix

\lstdefinestyle{sqlbox}{basicstyle=\scriptsize\ttfamily,breaklines=true,columns=fullflexible,keepspaces=true,showstringspaces=false,aboveskip=1pt,belowskip=1pt,xleftmargin=0pt}

\section{Dataset Descriptions}
\label{sec:datasets}

\begin{table*}[t]
\caption{Root causes of detected non-equivalences across three datasets.}
\label{tab:rootcauses}
\centering
\footnotesize
\resizebox{\textwidth}{!}{\begin{tabular}{llcp{14cm}}
\toprule
Dataset & Category & Count & Description \\
\midrule
\multirow{5}{*}{\rotatebox{90}{\textit{BIRDTrans}}}
& Case sensitivity & $\sim$25 & MySQL's default collation (\texttt{utf8\_general\_ci}) matches strings case-insensitively; PG is case-sensitive. \\
& Date functions & $\sim$20 & \texttt{YEAR()}/\texttt{DATE\_FORMAT()} $\to$ \texttt{TO\_CHAR()}/\texttt{EXTRACT()} produce different results on NULL dates or edge-case formats. \\
& Type casting & $\sim$10 & \texttt{CAST(... AS UNSIGNED)} silently truncates negatives in MySQL; DECIMAL vs REAL precision causes rounding divergence. \\
& NULL semantics & $\sim$8 & \texttt{NOT IN (subquery)} with NULLs returns different results due to three-valued logic interpretation differences. \\
& Result shape & $\sim$7 & Non-deterministic \texttt{ORDER BY ... LIMIT} returns different rows on ties; GROUP BY / DISTINCT semantics differ. \\
\midrule
\multirow{5}{*}{\rotatebox{90}{\textit{BUTTERTrans}}}
& NULL semantics & $\sim$10 & PG's \texttt{||} propagates NULL (any NULL operand $\to$ NULL); DuckDB's \texttt{concat()} treats NULL as empty string. \\
& Type/value & $\sim$10 & PG's \texttt{encode(..., 'hex')} returns lowercase (\texttt{ff}); DuckDB's \texttt{HEX()} returns uppercase (\texttt{FF}). DECIMAL precision differs. \\
& Function behavior & $\sim$10 & \texttt{TO\_CHAR(ts, 'Day')} returns \texttt{`Saturday'} in PG; \texttt{STRFTIME(ts, '\%W')} returns week number in DuckDB. \\
& Timezone & $\sim$5 & PG's \texttt{TO\_TIMESTAMP} returns timezone-aware datetime; DuckDB returns naive datetime. \\
& Execution model & $\sim$5 & \texttt{CREATE TABLE AS} conflicts when table exists; DDL inside query body handled differently. \\
\midrule
\multirow{6}{*}{\rotatebox{90}{\textit{BIRDSpider}}}
& NULL ordering & $\sim$11 & Translation adds \texttt{NULLS LAST}/\texttt{NULLS FIRST} to ORDER BY, changing which row is returned by \texttt{LIMIT 1} when NULLs exist. \\
& Numeric precision & $\sim$11 & PG uses higher-precision arithmetic for aggregations; combined with \texttt{ORDER BY agg LIMIT 1}, a different group may be selected. \\
& GROUP BY mismatch & $\sim$4 & PG requires all non-aggregated columns in GROUP BY; SQLite allows non-grouped columns and returns an arbitrary row. \\
& Integer division & $\sim$3 & SQLite truncates integer division (\texttt{5/3} $\to$ \texttt{1}); PG performs real division (\texttt{5/3} $\to$ \texttt{1.666}). \\
& Float precision & $\sim$4 & Last-digit floating-point differences in \texttt{SUM(Quantity * Price)} across engines. \\
& Date/function & $\sim$2 & \texttt{IIF} $\to$ \texttt{CASE WHEN} and \texttt{STRFTIME} $\to$ \texttt{TO\_CHAR} have edge-case differences on NULL or malformed dates. \\
\bottomrule
\end{tabular}}
\end{table*}

\noindent \textbf{BIRDTrans MySQL$\to$PostgreSQL} (461 pairs):
We use this dataset from the publicly available resources of DL-Bench~\cite{dlbench_paper}, which provides schemas and queries in multiple dialects (including MySQL and PostgreSQL) by leveraging existing schemas and queries from the BIRD dataset (BIRD provided schemas and queries in SQLite dialect). We use the provided artifacts as-is from DL-Bench's public GitHub repository\footnote{\url{https://github.com/DLBenchll/DLBench}} for our experiments.

\noindent \textbf{BUTTERTrans PostgreSQL$\to$DuckDB} (136 pairs):
Similar to BIRDTrans, we leverage this dataset from the publicly available resources of DL-Bench~\cite{dlbench_paper} as well. This dataset was created by leveraging popular DBMS test suites. We use the dataset artifacts (specific to PostgreSQL and DuckDB dialects) as-is from DL-Bench's public repository. We excluded 11 \texttt{EXPLAIN} queries from this dataset as they return engine-specific query plan text that is inherently non-comparable across dialects.

\noindent \textbf{BIRDSpider SQLite$\to$PostgreSQL} (438 pairs):
Includes both equivalent pairs (403) and non-equivalent pairs (35) with known semantic differences.
We use a deterministic, rule-based translator to create target PostgreSQL schemas for a subset of SQLite schemas from BIRD. We introspect the SQLite database to extract table and column definitions and then map each to a PostgreSQL version. This mapping is intentionally pragmatic and not robust; we allow SQLite types to collapse into a small set of PostgreSQL types and constraints, and allow indexes to be dropped in some cases. This imprecise conversion is beneficial as it can naturally yield non-equivalent (schema, query) pairs in PostgreSQL.

\section{Root Causes of Detected Non-equivalences}
\label{sec:rootcauses}

Table~\ref{tab:rootcauses} categorizes, via manual inspection, the non-equivalences detected across all three datasets (referenced from Section~\ref{sec:rq1}).

\section{Execution-Based Validation Setup}
\begin{figure}[t]
    \centering
    \includegraphics[width=0.4\textwidth]{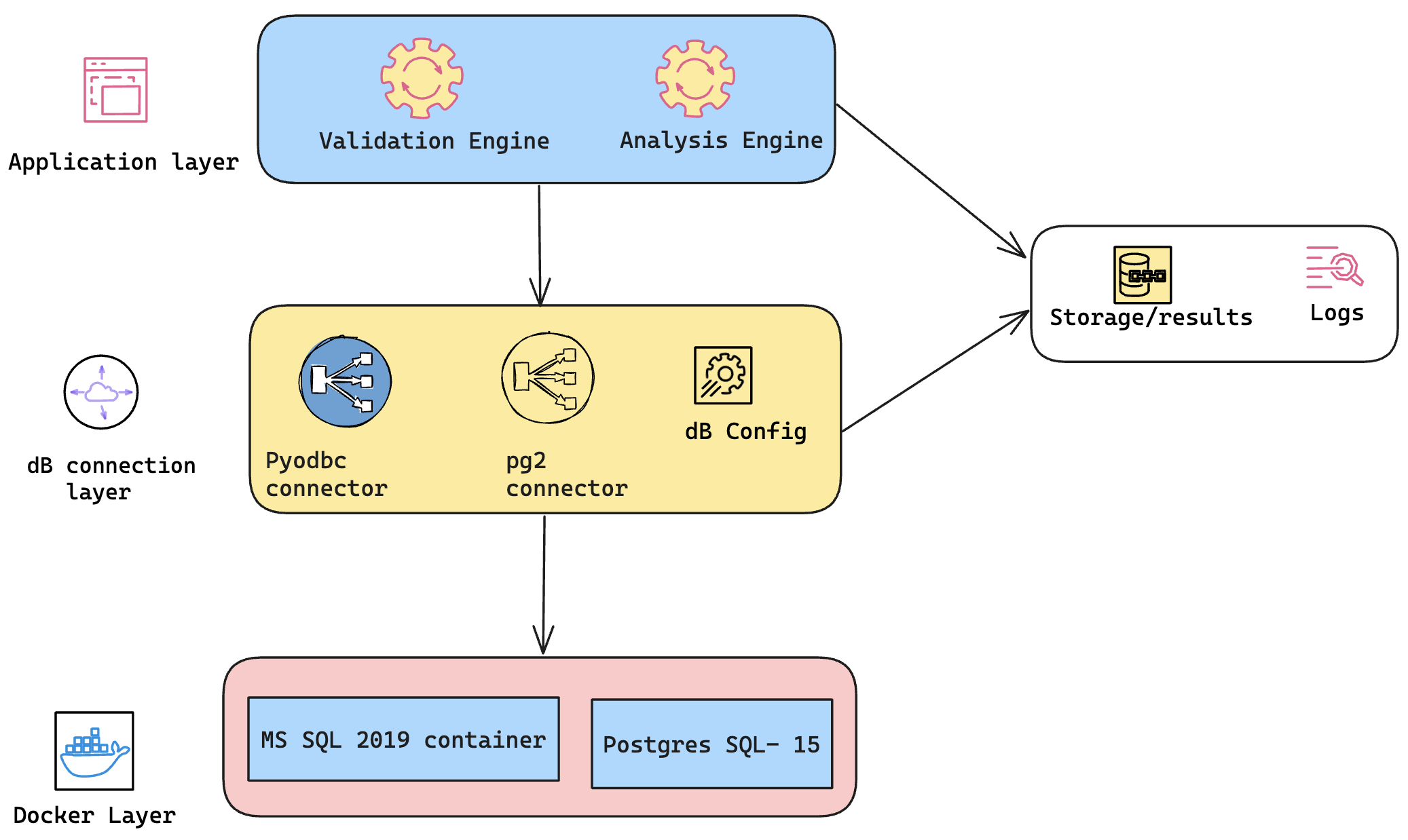}
    \caption{Execution-based validation using containerized databases. We illustrate the setup for a migration from MS~SQL to PostgreSQL; other dialect pairs follow the same architecture.}
    \label{EmpiricalValidationWorkflow}
\end{figure}

To validate migration equivalence, we execute the generated test data against real database engines and compare execution results.
We illustrate the setup using a migration from MS~SQL Server to PostgreSQL as a running example; the same architecture generalizes to other dialect pairs.
Fig.~\ref{EmpiricalValidationWorkflow} shows the execution-based validation workflow with three main layers: the application layer (validation and analysis engine), database connection layer (\textit{pyodbc}, \textit{psycopg}), and the dockerized containers hosting MS~SQL and PostgreSQL.
Not all database engines require Docker containers; lightweight engines such as SQLite can be instantiated in-process without containerization.
From a functional perspective, the execution-based validation stage consists of four main components.

\textbf{1. Database connection manager}: The database connection manager uses \textit{pyodbc} and \textit{psycopg} libraries to connect to the MS~SQL and PostgreSQL instances with the required test database name, test user credentials, and test server certificates. We create a \textit{cursor} and drop any existing database before creating a new instance:
\begin{tcolorbox}[colback=blue!3, colframe=blue!30, title=MS~SQL Server, boxsep=1pt, left=3pt, right=3pt, top=1pt, bottom=1pt, toptitle=1pt, bottomtitle=1pt, breakable, enhanced jigsaw]
\begin{lstlisting}[style=sqlbox]
IF EXISTS (SELECT name FROM sys.databases
           WHERE name = 'test_mssql_db')
  DROP DATABASE [test_mssql_db]
CREATE DATABASE test_mssql_db
\end{lstlisting}
\end{tcolorbox}

\begin{tcolorbox}[colback=teal!5, colframe=teal!40, title=PostgreSQL, boxsep=1pt, left=3pt, right=3pt, top=1pt, bottom=1pt, toptitle=1pt, bottomtitle=1pt, breakable, enhanced jigsaw]
\begin{lstlisting}[style=sqlbox]
DROP DATABASE IF EXISTS test_postgre_db;
CREATE DATABASE test_postgre_db;
\end{lstlisting}
\end{tcolorbox}

\textbf{2. Query executor}: This component executes the MS~SQL or PostgreSQL queries on an actual database engine using the connection established by the database connection manager. The results and logs of every query operation are recorded for comparison.

\textbf{3. Table manager}: The table manager handles the creation and deletion of tables in a given database, data insertion, and result extraction. Before creating tables, it drops all existing tables regardless of constraints:
\begin{tcolorbox}[colback=blue!3, colframe=blue!30, title=MS~SQL Server, boxsep=1pt, left=3pt, right=3pt, top=1pt, bottom=1pt, toptitle=1pt, bottomtitle=1pt, breakable, enhanced jigsaw]
\begin{lstlisting}[style=sqlbox]
DECLARE @sql NVARCHAR(MAX) = ''
-- Drop all foreign key constraints
SELECT @sql = @sql + 'ALTER TABLE '
  + QUOTENAME(TABLE_SCHEMA) + '.'
  + QUOTENAME(TABLE_NAME) + ' DROP CONSTRAINT '
  + QUOTENAME(CONSTRAINT_NAME) + ';'
FROM INFORMATION_SCHEMA.TABLE_CONSTRAINTS
WHERE CONSTRAINT_TYPE = 'FOREIGN KEY'
IF LEN(@sql) > 0 EXEC sp_executesql @sql
-- Drop all tables
SET @sql = ''
SELECT @sql = @sql + 'DROP TABLE '
  + QUOTENAME(TABLE_SCHEMA) + '.'
  + QUOTENAME(TABLE_NAME) + ';'
FROM INFORMATION_SCHEMA.TABLES
WHERE TABLE_TYPE = 'BASE TABLE'
IF LEN(@sql) > 0 EXEC sp_executesql @sql
\end{lstlisting}
\end{tcolorbox}

\begin{tcolorbox}[colback=teal!5, colframe=teal!40, title=PostgreSQL, boxsep=1pt, left=3pt, right=3pt, top=1pt, bottom=1pt, toptitle=1pt, bottomtitle=1pt, breakable, enhanced jigsaw]
\begin{lstlisting}[style=sqlbox]
DO $$ DECLARE r RECORD;
BEGIN
  FOR r IN (SELECT schemaname, tablename
            FROM pg_tables
            WHERE schemaname NOT IN
            ('information_schema',
             'pg_catalog', 'pg_toast'))
  LOOP
    EXECUTE 'DROP TABLE IF EXISTS '
      || quote_ident(r.schemaname)
      || '.'
      || quote_ident(r.tablename)
      || ' CASCADE';
  END LOOP;
END $$;
\end{lstlisting}
\end{tcolorbox}

After inserting the generated test data and executing the source and target queries, the table manager extracts all table contents from both database engines using \texttt{SELECT * FROM table\_name} and compares the results row-by-row.
This step validates that the two engines contain identical data prior to query execution, ensuring that any observed output difference is attributable to query semantics rather than data insertion discrepancies.

\textbf{4. Mutation handler}: This component coordinates the overall mutation-testing workflow, including table creation, synthetic data generation, query execution, result comparison, and cleanup operations.

\begin{figure}[t]
\begin{tcolorbox}[colback=blue!3, colframe=blue!30, title={\small Table Generator --- System Prompt}, boxsep=2pt, left=3pt, right=3pt, top=2pt, bottom=2pt, toptitle=1pt, bottomtitle=1pt]
\scriptsize
You are an SQL Table Mutator. Apply mutation operators to generate test tables that reveal faults in SQL query implementations across dialects.

\textbf{Mutation operators} (10 categories, 54 total; category 1 shown):

\textit{1. Data Value Mutations:}
\begin{itemize}[nosep,leftmargin=*,itemsep=0pt]
\item \texttt{NULL\_INSERTION}: Replace non-null values with NULL
\item \texttt{NULL\_REMOVAL}: Replace NULL with valid data
\item \texttt{VALUE\_REPLACEMENT}: Replace with different same-type values
\item \texttt{BOUNDARY\_VALUE}: Use min/max, empty/long strings
\item \texttt{EXTREME\_VALUE}: Insert extremely large/small values
\item \texttt{SPECIAL\_CHARACTER}: Unicode, escape sequences
\end{itemize}
\textit{2. Row-Level} (6) $|$ \textit{3. Column} (3) $|$ \textit{4. Constraint} (6) $|$ \textit{5. Cardinality} (5) $|$ \textit{6. EER} (8) $|$ \textit{7. Temporal} (4) $|$ \textit{8. String} (5) $|$ \textit{9. Relationship} (4) $|$ \textit{10. Distribution} (4)

Strategy: use kill matrix to identify under-killed mutants and generate data targeting them.
\end{tcolorbox}
\vspace{-0.5em}
\begin{tcolorbox}[colback=gray!5, colframe=gray!40, title={\small Table Generator --- User Prompt Template}, boxsep=2pt, left=3pt, right=3pt, top=2pt, bottom=2pt, toptitle=1pt, bottomtitle=1pt]
\scriptsize
\ttfamily
Generate \{\{k\}\} mutated SQL tables:\\[1pt]
1. SQL Query Lists: \{\{sql\_query\_lists\}\}\\
2. Previously Generated Tables: \{\{tables\}\}\\
3. Mutation Matrix:\\
\quad matrix[i][j][k]: 1 if table i kills\\
\quad query k of type j; 0 otherwise\\
\quad \{\{mutation\_matrix\}\}\\
4. Database Schema: \{\{table\_schema\}\}\\[2pt]
\normalfont Output: list operators applied, provide INSERT statements in JSON code blocks.
\end{tcolorbox}
\caption{LLM prompt (excerpt) for the table generator.}
\label{fig:prompt_table}
\end{figure}

\begin{figure}[t]
\begin{tcolorbox}[colback=blue!3, colframe=blue!30, title={\small Query Mutant Generator --- System Prompt}, boxsep=2pt, left=3pt, right=3pt, top=2pt, bottom=2pt, toptitle=1pt, bottomtitle=1pt]
\scriptsize
You are an SQL Query Mutator. Apply MINIMAL (single) mutation operators to create subtle, hard-to-kill query mutants.

\textbf{Mutation operators} (11 categories, 61 total; category 1 shown):

\textit{1. SQL Clause Mutation (SC):}
\begin{itemize}[nosep,leftmargin=*,itemsep=0pt]
\item \texttt{SC\_SELECT\_COLUMN}: Replace/add/remove SELECT columns
\item \texttt{SC\_JOIN\_TYPE}: Change join type (INNER/LEFT/RIGHT/FULL)
\item \texttt{SC\_DISTINCT}: Add or remove DISTINCT
\item \texttt{SC\_GROUP\_BY}: Modify GROUP BY clause
\item \texttt{SC\_HAVING}: Modify HAVING clause
\item \texttt{SC\_ORDER\_BY}: Modify ORDER BY clause
\item \texttt{SC\_TOP\_N}: Modify TOP/LIMIT clause
\item \texttt{SC\_UNION}: UNION $\leftrightarrow$ UNION ALL
\end{itemize}
\textit{2. Operator} (10) $|$ \textit{3. Condition} (7) $|$ \textit{4. Aggregate} (4) $|$ \textit{5. NULL} (4) $|$ \textit{6. Expression} (6) $|$ \textit{7. Subquery} (5) $|$ \textit{8. Join} (5) $|$ \textit{9. Set} (3) $|$ \textit{10. CTE} (3) $|$ \textit{11. DML} (4)

Goal: create mutations killed by as few tables as possible.
\end{tcolorbox}
\vspace{-0.5em}
\begin{tcolorbox}[colback=gray!5, colframe=gray!40, title={\small Query Mutant Generator --- User Prompt Template}, boxsep=2pt, left=3pt, right=3pt, top=2pt, bottom=2pt, toptitle=1pt, bottomtitle=1pt]
\scriptsize
\ttfamily
Generate \{\{k\}\} mutated SQL queries:\\[1pt]
1. Original SQL Queries: \{\{sql\_queries\}\}\\
2. Query Type: \{\{query\_type\}\}\\
3. Previously Generated Tables: \{\{tables\}\}\\
4. Mutation Matrix:\\
\quad matrix[i][k]: 1 if table i kills\\
\quad query k; 0 otherwise\\
\quad \{\{mutation\_matrix\}\}\\
5. Database Schema: \{\{table\_schema\}\}\\[2pt]
\normalfont Output: identify SINGLE operator per query, provide mutated SQL in code blocks.
\end{tcolorbox}
\caption{LLM prompt (excerpt) for the query mutant generator.}
\label{fig:prompt_query}
\end{figure}

\begin{figure}[t]
\begin{tcolorbox}[colback=blue!3, colframe=blue!30, title={\small LLM-as-Judge --- System Prompt (excerpt)}, boxsep=2pt, left=3pt, right=3pt, top=2pt, bottom=2pt, toptitle=1pt, bottomtitle=1pt]
\scriptsize
You are an expert judging equivalence between a \texttt{\{\{src\_dialect\}\}} query and a \texttt{\{\{tgt\_dialect\}\}} query: decide whether they return the same result for every database state allowed by the schema.

\textbf{Consider dialect-specific differences}: NULL/three-valued logic, case sensitivity and collation, trailing-space/empty-string, integer-vs-real division, rounding/precision, date/time functions, implicit coercion, empty-set aggregates, sort order and NULL positioning, LIMIT/OFFSET determinism, and set-operation semantics.

\textbf{Answer \texttt{UNKNOWN}} for stored procedures/UDFs with unknown implementation, invalid query structure, or otherwise ambiguous cases.

\textbf{Output format} --- respond with a JSON dictionary:
{\ttfamily
\{\\
\quad "result": "EQUIVALENT" |\\
\quad\quad "NON-EQUIVALENT" | "UNKNOWN",\\
\quad "explanation": "..."\\
\}
}
\end{tcolorbox}
\vspace{-0.5em}
\begin{tcolorbox}[colback=gray!5, colframe=gray!40, title={\small LLM-as-Judge --- User Prompt Template}, boxsep=2pt, left=3pt, right=3pt, top=2pt, bottom=2pt, toptitle=1pt, bottomtitle=1pt]
\scriptsize
\ttfamily
Given the following queries, generate your judgement in the Output format above.\\[2pt]
\{\{src\_dialect\}\} Query: \{\{src\_query\}\}\\
\{\{tgt\_dialect\}\} Query: \{\{tgt\_query\}\}\\
\{\{src\_dialect\}\} Table Schema: \{\{src\_schema\}\}\\
\{\{tgt\_dialect\}\} Table Schema: \{\{tgt\_schema\}\}\\[2pt]
\normalfont Output: a JSON dictionary with keys \texttt{result} and \texttt{explanation}.
\end{tcolorbox}
\caption{LLM-as-judge prompt (excerpt).}
\label{fig:prompt_judge}
\end{figure}

\section{Extension to Stored Procedures}
While the main paper focuses on SELECT query equivalence, our approach naturally extends to stored procedures and user-defined functions.
For stored procedures, the execution model differs: rather than comparing query result sets, we compare the database state (all table contents) after executing the procedure on both engines with identical input data.
The mutation operators are adapted accordingly, i.e., the query generator produces mutants of the procedure body (e.g., modifying control flow, altering variable assignments, changing cursor logic) and the call statements, while the table generator still produces input data aimed at exercising different execution paths.

\section{In-Distribution Calibration: Additional Splits}

Table~\ref{tab:calibration_2080} shows in-distribution calibration results on BIRDTrans for the 20/80 and 80/20 splits (10 random repeats each), complementing the 50/50 split in the main paper.

\begin{table}[t]
\caption{In-distribution calibration on BIRDTrans (20/80 split, 10 repeats).}
\vspace{-0.5em}
\label{tab:calibration_2080}
\centering
\small
\resizebox{0.8\columnwidth}{!}{\begin{tabular}{lccccc}
\toprule
$\mu$ & Est.\ FNR & Prec. & Recall & FNR & FPR \\
\midrule
\multicolumn{6}{l}{\textit{Sonnet 4.6 $(4,3)$}} \\
0 (MT only) & 29.5\% & 100\% & 69.4\% & 30.6\% & 0\% \\
1/6 & 17.4\% & 46.8\% & 69.4\% & 30.6\% & 14.2\% \\
2/6 & 13.5\% & 31.2\% & 69.4\% & 30.6\% & 27.6\% \\
3/6 & 10.9\% & 21.2\% & 69.4\% & 30.6\% & 46.5\% \\
4/6 & 7.7\% & 18.0\% & 75.1\% & 24.9\% & 61.7\% \\
5/6 & 6.0\% & 14.9\% & 78.0\% & 22.0\% & 80.4\% \\
1.0 & 5.9\% & 14.5\% & 86.9\% & 13.1\% & 92.3\% \\
\midrule
\multicolumn{6}{l}{\textit{Opus 4.6 $(4,3)$}} \\
0 (MT only) & 26.6\% & 100\% & 83.1\% & 16.9\% & 0\% \\
1/6 & 17.9\% & 53.1\% & 83.1\% & 16.9\% & 13.0\% \\
2/6 & 14.2\% & 47.9\% & 83.1\% & 16.9\% & 15.9\% \\
3/6 & 10.9\% & 37.6\% & 83.1\% & 16.9\% & 24.4\% \\
4/6 & 7.7\% & 28.6\% & 84.7\% & 15.3\% & 37.4\% \\
5/6 & 5.0\% & 21.1\% & 86.3\% & 13.7\% & 57.0\% \\
1.0 & 3.8\% & 16.6\% & 88.7\% & 11.3\% & 78.5\% \\
\bottomrule
\end{tabular}}
\vspace{-0.5em}
\end{table}

\begin{table}[t]
\caption{In-distribution calibration on BIRDTrans (80/20 split, 10 repeats).}
\vspace{-0.5em}
\label{tab:calibration_8020}
\centering
\small
\resizebox{0.8\columnwidth}{!}{\begin{tabular}{lccccc}
\toprule
$\mu$ & Est.\ FNR & Prec. & Recall & FNR & FPR \\
\midrule
\multicolumn{6}{l}{\textit{Sonnet 4.6 $(4,3)$}} \\
0 (MT only) & 29.7\% & 100\% & 64.4\% & 35.6\% & 0\% \\
1/6 & 17.6\% & 47.8\% & 64.4\% & 35.6\% & 13.7\% \\
2/6 & 13.9\% & 31.1\% & 64.4\% & 35.6\% & 27.8\% \\
3/6 & 11.0\% & 21.1\% & 64.4\% & 35.6\% & 47.1\% \\
4/6 & 7.9\% & 17.5\% & 69.3\% & 30.7\% & 63.4\% \\
5/6 & 6.1\% & 14.9\% & 71.9\% & 28.1\% & 80.0\% \\
1.0 & 6.1\% & 15.1\% & 84.9\% & 15.1\% & 92.2\% \\
\midrule
\multicolumn{6}{l}{\textit{Opus 4.6 $(4,3)$}} \\
0 (MT only) & 26.5\% & 100\% & 84.9\% & 15.1\% & 0\% \\
1/6 & 18.0\% & 57.1\% & 84.9\% & 15.1\% & 11.9\% \\
2/6 & 14.5\% & 50.6\% & 84.9\% & 15.1\% & 15.5\% \\
3/6 & 11.1\% & 39.4\% & 84.9\% & 15.1\% & 24.4\% \\
4/6 & 8.0\% & 29.9\% & 86.1\% & 13.9\% & 37.8\% \\
5/6 & 5.6\% & 22.8\% & 87.7\% & 12.3\% & 55.3\% \\
1.0 & 3.7\% & 18.2\% & 88.8\% & 11.2\% & 74.6\% \\
\bottomrule
\end{tabular}}
\vspace{-0.5em}
\end{table}

\section{LLM Prompts}
\label{sec:prompts}

\subsection{Generator Prompts}
Figures~\ref{fig:prompt_table} and~\ref{fig:prompt_query} show the excerpted system and user prompts for the LLM table generator and query mutant generator described in Section~\ref{sec: approach_llm}.

\subsection{LLM-as-Judge Prompt}
Figure~\ref{fig:prompt_judge} shows the excerpted system and user prompt templates used for the LLM-as-judge baseline in Section~\ref{sec:baseline}. Placeholders of the form \texttt{\{\{...\}\}} are substituted with the source/target dialects, the query pair, and the corresponding schemas.

\end{document}